\documentclass[nofootinbib,reprint,amssymb,superscriptaddress,twocolumn]{revtex4-2}
\usepackage{graphicx} 
\usepackage{amsmath}
\usepackage{amssymb}
\usepackage{hyperref}
\usepackage{tikz}
\usepackage{braket}
\usepackage{mathtools}
 
\newcommand{\Var}{\ensuremath{{\text{Var}}}} 
\newcommand{\diag}{\ensuremath{{\text{diag}}}} \newcommand{\QFI}{\mathcal J_{\mathrm Q}}   
\newcommand{\Tr}{\ensuremath{{\text{Tr}}}}

\newtheorem{theorem}{Theorem}

\newtheorem{proposition}{Proposition}

\newenvironment{proof}[1][Proof]{\noindent\textbf{#1.} }{\ \rule{0.5em}{0.5em}}

\usepackage{soul}
\def\QUICS{Joint Center for Quantum Information and Computer Science,
NIST/University of Maryland, College Park, Maryland 20742, USA}
\def\JQI{Joint Quantum Institute, NIST/University of Maryland, College Park, Maryland 20742, USA}

\begin{document}
 \title{Optimal multifunction estimation in quantum sensor networks}

\author{Lorc{\'a}n O Conlon}
\email{lorcanconlon@gmail.com}
\affiliation{\JQI}
\affiliation{\QUICS}
\author{Erfan~Abbasgholinejad}
\affiliation{\JQI}
\affiliation{\QUICS}
\author{Zhi-Yuan Wei}
\affiliation{\JQI}
\affiliation{\QUICS}
\author{Jacob Bringewatt}
\affiliation{Volgenau Department of Physics, United States Naval Academy, Annapolis, MD 21402, USA}

\author{Alexey~V.~Gorshkov}
\affiliation{\JQI}
\affiliation{\QUICS}

\begin{abstract}
A standard task for a quantum sensor network is to simultaneously estimate several functions of unknown Hamiltonian parameters. 
Determining the fundamental precision limits for this task has remained an outstanding challenge, requiring joint optimization of probe states, measurements, and sensing
controls. In a local estimation framework, for noiseless, time-independent Hamiltonian models, we show that dynamic control is not required to achieve the ultimate attainable precision. Not only does this simplify any experimental realisation, it allows us to formulate the exact locally unbiased optimum as a semidefinite program. 
This semidefinite program also yields probe states and measurements that achieve this optimum.
For estimating bosonic displacements subject to an energy constraint, we prove that Gaussian probes are optimal. We present qubit examples that illustrate the different levels of incompatibility present in multifunction estimation. These examples demonstrate that the optimal protocol can have a growing advantage over the existing multifunction estimation protocols. For one of the examples, we provide a finite sample estimation protocol as a step towards removing the need for asymptotically many samples and large prior knowledge.
\end{abstract}

\maketitle

\section{Introduction}
Quantum sensing enables the precise measurement of physical quantities through quantum probe states~\cite{slussarenko2017unconditional,mccormick2019quantum,marciniak2022optimal,leibfried2004toward}, controls~\cite{yuan2015optimal,yuan2016sequential,liu2017control,zhou2018achieving} and measurements~\cite{roccia2018entangling,parniak2018beating,hou2018deterministic,conlon2023approaching,conlon2023discriminating}. A particularly important application of quantum sensing is in estimating the parameters of an unknown Hamiltonian~\cite{giovannetti2011advances}. For estimating a single unknown parameter, the fundamental limit on the variance with which it can be estimated is set by the semi-norm of the Hamiltonian~\cite{boixo2007generalized}. The corresponding limits when estimating multiple unknown parameters are more complicated to compute~\cite{conlon2026deciding}. Recently there has been significant interest in estimating a single function of multiple unknown parameters~\cite{eldredge2018optimal,Proctor2018,oh2020optimal,Qian2021,triggiani2021heisenberg,hamann2022approximate,Ehrenberg2023,Bringewatt2024,abbasgholinejad2025optimally,Bate2025}, striking a balance between single and multiparameter estimation (note that this is often referred to as distributed quantum sensing~\cite{zhang2021distributed,zhuang2018distributed}). This problem has been studied in proof of principle quantum sensor network experiments~\cite{guo2020distributed,liu2021distributed,malia2022distributed,kim2024distributed}. Recently, the ultimate limits of estimating a single function encoded in an arbitrary Hamiltonian (and a saturating protocol) have been determined~\cite{Abbasgholinejad2026,hu2025optimal}, while the ultimate limits of multifunction estimation remain elusive~\cite{rubio2020quantum,bringewatt2021protocols}.


Unfortunately, when estimating multiple parameters or functions simultaneously,  the limits set by Ref.~\cite{boixo2007generalized} are not necessarily attainable. This is due to incompatibility at two distinct levels. First, the optimal probe state for estimating each parameter may be different~\cite{albarelli2022probe}. For estimating $p$ parameters, one strategy to deal with this is to divide the total sensing time into $p$ intervals, and use each interval to measure each parameter. This will generally be suboptimal compared to estimating all parameters simultaneously~\cite{gorecki2022multiple,gorecki2022multiparameter}. For example, through the use of an entangled ancilla we can estimate all parameters simultaneously, in a strategy that subsumes the above individual estimation strategy. When estimating all parameters simultaneously, a second incompatibility arises: measurement incompatibility. When the optimal measurements for estimating individual parameters do not commute, the limit set by the quantum Cram\'er--Rao bound (QCRB) may not be attainable in general~\cite{conlon2025role}. In this setting it is common to turn to other Cram\'er--Rao bounds~\cite{holevo2011probabilistic,nagaoka2005new,nagaoka2005generalization,conlon2021efficient}, which are more complex to compute, making it harder to find the optimal probe state and controls.

However, for the special case of pure state probes Matsumoto has proven that the optimal precision is given by the Holevo Cram\'er--Rao bound (HCRB)~\cite{matsumoto2002}. Building on this result optimal protocols for multiparameter estimation of Hamiltonian parameters have been developed~\cite{gorecki2020optimal}. 
 In the local parameter estimation framework, where the unknown parameters are approximately known, the optimal precision can be attained using passive ancillas and no control during sensing beyond a fixed, time-independent Hamiltonian that cancels the signal Hamiltonian at the estimated parameter values~\cite{gorecki2020optimal}. Optimal protocols in the more general setting involving mixed states remain hard to compute~\cite{HayashiOuyang2024,conlon2026deciding}. 


In this work, we extend these results to optimal multifunction estimation. Our first main result is an explicit semidefinite program for
the exact locally attainable precision of estimating several functions of the Hamiltonian parameters. The optimization retains local-unbiasedness constraints in every parameter direction, including nuisance directions, and yields both an optimal probe and an attaining measurement. An immediate consequence of this is that in the same local framework dynamic control is not needed for optimal multifunction estimation. Note that this is not in disagreement with other results that have demonstrated that some control is needed~\cite{yuan2015optimal,yuan2016sequential,liu2017control,zhou2018achieving}. Furthermore, here we consider time-independent Hamiltonians; for time dependent Hamiltonians dynamic control may be necessary~\cite{pang2017optimal}. 

Finally, we extend a recent approach to computing the HCRB for Gaussian systems~\cite{ChangGenoniAlbarelli2026} to multifunction estimation with an optimal probe state. For bosonic displacement models, this framework is particularly informative. Under a bound on the total mean photon number of the
sensing modes, the optimal locally attainable precision depends on the probe
only through its sensing covariance matrix. Every admissible
covariance has a Gaussian realization and a pure Gaussian purification. Consequently, Gaussian probes attain the optimum over all probes, and the joint probe-and-measurement optimization
reduces to a finite semidefinite program. We illustrate this result through simultaneous estimation of the two quadratures, motivated by coherent-field
reconstruction in bosonic dark-matter sensor
networks~\cite{Brady2022EntangledSensors}.

These results present a pathway towards quantum sensor networks capable of optimally estimating many functions simultaneously. The experimental simplicity also paves the way for a proof of principle experimental demonstration. The layout of this paper is as follows. In Section~\ref{sec:prelim} we introduce the preliminary material. In Section~\ref{sec:singlefun} we discuss single function estimation to demonstrate why dynamic control is not required. Then in Section~\ref{sec:Hamiltonian-and-function-estimation} we present our main result regarding multiple function estimation: an optimal protocol for estimating multiple functions of Hamiltonian parameters simultaneously. In Section~\ref{sec:function-examples} we present some illustrative examples, showing the benefit of estimating multiple functions simultaneously. Finally, in Section~\ref{sec:discussion} we provide concluding remarks. 

{\color{black}
\section{Preliminaries}
\label{sec:prelim}
We begin by stating the problem of interest in Section~\ref{subsec:problem}. We then introduce single-parameter estimation (Section~\ref{subsec:singlepar}), single function estimation (Section~\ref{subsec:singlefun}), multiparameter estimation (Section~\ref{subsec:multipar}), and multifunction estimation (Section~\ref{subsec:multifun}).
\subsection{Problem statement}
\label{subsec:problem}
Consider a quantum sensor evolving under a Hamiltonian that depends on a vector of $p$ unknown parameters, $\boldsymbol\theta$:
\begin{equation}
    H_0(\boldsymbol\theta)
    =H_0(\boldsymbol\theta_0)
      +\sum_{j=1}^{p}(\theta_j-\theta_{0,j})G_j
+O(\|\boldsymbol\theta-\boldsymbol\theta_0\|^2),
    \label{eq:null-point-linearization}
\end{equation}
where $G_j:=\left.\partial_jH_0(\boldsymbol\theta)\right|_{\boldsymbol\theta_0}$. Throughout this work, we impose the null-point condition
\begin{equation}
    H_0(\boldsymbol\theta_0)=cI_S\;,
    \label{eq:null-point-condition}
\end{equation}
where $c$ is a constant and $I_s$ denotes the identity matrix on the sensing system. This assumption effectively cancels the known part of the Hamiltonian. One can think of this as an assumption of this work, or it can alternatively be thought of as an assumption on the minimum level of control we require. Indeed this assumption is equivalent to assuming ideal time-independent control is applied, to ensure that we remain close to the null-point (as we show below, this fixed cancellation is sufficient: the optimal locally unbiased precision can be attained with passive ancillas and no additional control Hamiltonian or sensor–ancilla interaction during the sensing interval). 
The scalar $c$ produces only a global phase and will be omitted. 
A sensing protocol proceeds as follows: a probe state is prepared, the joint
system evolves for an interrogation time $T$, and a final measurement is
performed. We allow the probe state and the measurement to be optimized. The sensor may be supplemented by arbitrary ancillas that are not directly coupled to the unknown parameters. 

Our primary interest is not necessarily in reconstructing the full parameter
vector $\boldsymbol\theta$.  Instead, we consider a vector of $r\leq p$ smooth
functions
\begin{equation}
    \boldsymbol f(\boldsymbol\theta)
    =
    \begin{pmatrix}
        f_1(\boldsymbol\theta)\\
        \vdots\\
        f_r(\boldsymbol\theta)
    \end{pmatrix},
    \label{eq:function-vector}
\end{equation}
which we wish to estimate simultaneously.  At an operating point
$\boldsymbol\theta_0$, define the Jacobian
\begin{equation}
    A_{\mu i}
    =
    \left.
    \frac{\partial f_\mu}
    {\partial\theta_i}
    \right|_{\boldsymbol\theta_0},
    \qquad
    A\in\mathbb R^{r\times p}.
    \label{eq:function-Jacobian}
\end{equation}
For an estimator $\hat{\boldsymbol f}$, let
\begin{equation}
\label{eq:varf}
    V_f
    =
    \operatorname{Cov}_{\boldsymbol\theta_0}
    (\hat{\boldsymbol f})
\end{equation}
denote its covariance matrix with elements $V_{f,ij}=\mathbb{E}[(\hat{f}_i-f_i)(\hat{f}_j-f_j)]$.  Given a positive weight matrix
$W\in\mathbb R^{r\times r}$, the figure of merit to be minimized is the weighted cost
\begin{equation}
    C_f(W)
    =
    \operatorname{Tr}(W V_f).
    \label{eq:function-cost}
\end{equation}
We require local unbiasedness at $\boldsymbol\theta_0$, so that
    
\begin{align}
    \mathbb E_{\boldsymbol\theta_{0}}[\hat f_{\mu}]
    &=f_{\mu}(\boldsymbol\theta_{0}),\\
    \left.\partial_{i}
    \mathbb E_{\boldsymbol\theta}[\hat f_{\mu}]
    \right|_{\boldsymbol\theta_{0}}
    &=A_{\mu i}\;,   \label{eq:function-local-unbiasedness}
\end{align}
where $\partial_{i}$ denotes the derivative with respect to $\theta_i$. The case $r=p$ with an invertible $A$ is simply a local reparameterization of
the original parameter-estimation problem, i.e.~a different weight matrix in regular multiparameter estimation.  The genuinely distinct function estimation problem arises when $r<p$, in which case the remaining parameter
directions act as nuisance parameters. 

Before proceeding, it is worth elaborating on our assumption of operating at the null-point (local estimation). While this is standard in quantum multiparameter estimation~\cite{gorecki2020optimal}, at first glance it appears to raises additional questions for function estimation. For example, if one first has to learn all $p$ parameters $\boldsymbol \theta$ to ensure operating at the null-point is possible, this can introduce an overhead proportional to $p$. If $r\ll p$, this can introduce a very significant cost. However, as we show in Appendix~\ref{apen:global}, our assumption is  justified when the entire sensing process is then repeated $\nu$ times (thus the total sensing time would be $\nu T$). It is known that when $\nu\to\infty$ the local framework used here is justified, see e.g.~\cite{demkowicz2020multi}. In this setting one can use some vanishing fraction of the repetitions (e.g. $\sqrt{\nu}$) to localise an estimate of $\boldsymbol\theta$ before using the remaining repetitions to do local estimation. For $\nu\to\infty$, the first stage uses a negligible fraction of samples. 

Unfortunately the assumption $\nu\to\infty$ introduces a new issue. Sensing protocols that rely on this assumption can only achieve Heisenberg scaling in $T$ and not $\nu$, i.e.~the attainable mean squared error (MSE) scales as $1/(\nu T^2)$. For practical protocols, it is desirable to have Heisenberg scaling in the total sensing time. While we address this issue for specific examples in Section~\ref{sec:function-examples}, for this reason, the results that follow should be thought of as a fundamental limit of multifunction estimation. The bound we present is attainable when operating at the null-point, but in practice a corrective factor will be introduced~\cite{Gorecki2020Pi} when operating away from this regime.

\subsection{Single-parameter Hamiltonian estimation}
\label{subsec:singlepar}
For a single unknown parameter coupled to a time-independent generator via the Hamiltonian $H(\theta)=\theta G$, the corresponding unitary evolution is $U_\theta(T)=e^{-i\theta T G}$. For a pure probe state $\ket{\psi}$, the quantum Fisher information (QFI) following this unitary encoding is
\begin{equation}
    \QFI
    =
    4T^2\operatorname{Var}_{\psi}(G)\;,
\end{equation}
where $\operatorname{Var}_{\psi}(G)$ denotes the variance of the operator $G$ with respect to the state $\ket{\psi}$.
Defining the spectral semi-norm as $\|G\|_{\mathrm s}:=\lambda_{\max}(G)-\lambda_{\min}(G)$, where $\lambda_{\max}(G)$ and $\lambda_{\min}(G)$ are the largest and the smallest eigenvalues of $G$, respectively, the QCRB is minimised as~\cite{boixo2007generalized}
\begin{equation}
    \operatorname{Var}(\hat\theta)
    \geq \frac{1}{\nu\QFI}=
    \frac{1}{\nu T^2\|G\|_{\mathrm s}^2}
    \label{eq:single-parameter-CRB}
\end{equation}
after $\nu$ independent repetitions. For the main results in this paper, we consider repeating the same estimation protocol $\nu$ times, which simply divides the covariance by $\nu$. As such, going forward we shall drop any dependence on $\nu$ unless we are considering explicit finite sample protocols. Note that in doing so we are implicitly considering local estimation around a known operating point. In particular, when considering global estimation, this can introduce constant factor overheads, e.g.~the so-called $\pi$-corrected Heisenberg limit~\cite{Gorecki2020Pi}. The bound in Eq.~(\ref{eq:single-parameter-CRB}) can be achieved by preparing a superposition of the eigenvectors corresponding to the maximum and minimum eigenvalues of $G$, $(\ket{\lambda_{\max}}+\ket{\lambda_{\min}})/\sqrt{2}$.

More generally, consider a Hamiltonian containing both parameter-dependent and parameter-independent terms,
\begin{equation}
    H(\theta)=\theta G+H_c(t)\;,
\end{equation}
where $H_c(t)$ represents arbitrary control operations
Boixo \emph{et al.}\ showed that the above spectral-diameter bound remains valid even
in the presence of such parameter-independent interactions and adaptive
couplings to ancillas~\cite{boixo2007generalized}.

\subsection{Single-function Hamiltonian estimation}
\label{subsec:singlefun}
We next consider estimating a single scalar function $f(\boldsymbol\theta)$ of several unknown Hamiltonian parameters, with gradient  $\boldsymbol a   =\nabla_{\boldsymbol\theta}f\big|_{\boldsymbol\theta_0}.$ Although this is formally a multiparameter problem, the relevant local
quantity is only a single direction in parameter space. For a vector
$\boldsymbol\beta\in\mathbb R^p$ satisfying
\begin{equation}
    \boldsymbol a^{\mathsf T}\boldsymbol\beta=1,
    \label{eq:beta-constraint}
\end{equation}
and a Hamiltonian that is linear in the parameters (as in Eq.~\eqref{eq:null-point-linearization}), the effective generator along this direction is
\begin{equation}
   G_{\boldsymbol\beta}
    =
    \sum_i\beta_i G_i.
\end{equation}
The corresponding scalar quantum Cram\'er--Rao bound is
\begin{equation}
    \operatorname{Var}(\hat f)
    \geq
    \frac{1}
    {T^2\|G_{\boldsymbol\beta}\|_{\mathrm s}^2}.
\end{equation}
Optimizing over all directions satisfying Eq.~\eqref{eq:beta-constraint} gives~\cite{Abbasgholinejad2026}
\begin{equation}
    \operatorname{Var}(\hat f)
    \geq
    \frac{\gamma^2(\boldsymbol G|\boldsymbol a)}
    {T^2},
    \quad
    \gamma(\boldsymbol G|\boldsymbol a)
    =
    \left[
    \min_{\boldsymbol\beta:\,
    \boldsymbol a^{\mathsf T}\boldsymbol\beta=1}
    \left\|
    \sum_i\beta_i G_i
    \right\|_{\mathrm s}
    \right]^{-1}.
    \label{eq:scalar-function-bound}
\end{equation}
Recent work has shown that the optimized single-parameter bound in
Eq.~\eqref{eq:scalar-function-bound} is tight for a general set of,
possibly noncommuting, Hamiltonian generators and has provided a protocol that
attains the bound~\cite{Abbasgholinejad2026}.  Thus, although estimating
$f(\boldsymbol\theta)$ depends on several unknown parameters, its ultimate
precision for a single scalar function can be reduced to an optimization over
ordinary single-parameter sensing problems. In Appendix~\ref{subsubsec:nuisance} we examine the connection with nuisance parameter estimation.


\subsection{Multiparameter estimation and measurement incompatibility}
\label{subsec:multipar}
When estimating multiple parameters simultaneously, the bound in Eq.~\eqref{eq:single-parameter-CRB} is no longer a tight bound in general. We elaborate on the reasons for this in Appendix~\ref{subsec:Boixo-joint-attainability}. Generally, for multiparameter estimation, one relevant quantity is the QFI matrix. For a pure state $\ket{\psi}$, estimating parameters as in Eq.~\eqref{eq:null-point-linearization} without control (in the local setting), the QFI matrix has elements
\begin{equation}
    \mathcal{J}_{\text{Q},ij}=4T^2\left(\bra{\psi}\{G_i,G_j\}\ket{\psi}/2-\bra{\psi}G_i\ket{\psi}\bra{\psi}G_j\ket{\psi}\right)\;,
\end{equation}
where $\{A,B\}$ denotes the anticommutator between $A$ and $B$. The QFI matrix bounds the covariance matrix of unbiased estimates of $\theta_i$, denoted $\hat{\theta}_i$:
\begin{equation}
    V_{ij}=\mathbb{E}[(\hat{\theta}_i-\theta_i)(\hat{\theta}_j-\theta_j)]\;.
\end{equation}
The unbiased conditions on $\hat{\theta}_i$ are that $\mathbb{E}[\hat{\theta}_i]=\theta_i$ to first order around a known operating point $\boldsymbol \theta_0$. Under these conditions we have
\begin{equation}
\label{eq:QCRB}
    V\geq\QFI^{-1}\;,
\end{equation}
and the inequality is not generally tight for estimating multiple parameters~\cite{ragy2016compatibility,conlon2025role}.

In general for multiparameter estimation, as the QCRB is not tight, we turn to other Cram\'er--Rao bounds such as the HCRB. As mentioned in the introduction, Matsumoto introduced a framework for finding the optimal measurement when restricted to pure output states~\cite{matsumoto2002}. As we are only interested in pure state evolution for this work, we describe this framework in detail. Note that multiparameter estimation is a special case of multifunction estimation. This can be observed by choosing the functions $f_i$ to simply be the individual parameters $f_i=\theta_i$. In this setting the quantity of interest is the smallest possible attainable cost in Eq.~\eqref{eq:function-cost}, which we denote $C_{\mathrm{att}}$. Matsumoto's work gives a direct characterization
of this quantity~\cite{matsumoto2002}.

We first introduce an ancilla mode such that $\ket{\Psi_{\rho}}_{SR}$ is a pure probe state with a reduced state on the sensing mode of
$\rho=\text{Tr}_{R}\ket{\Psi_{\rho}}\!\bra{\Psi_{\rho}}$. Allowing a known, parameter-independent control Hamiltonian
$H_{\mathrm c}(s)$, the controlled propagator is
\begin{equation}
U_{\boldsymbol\theta}(T)
=
\mathcal T\exp\!\left[
-i\int_0^T
\left(
H_0(\boldsymbol\theta)\otimes I_A
+
H_{\mathrm c}(s)
\right)\,\mathrm ds
\right],
\end{equation}
where $\mathcal T$ denotes time ordering and
$H_{\mathrm c}(s)$ may act jointly on the sensing system
and the ancilla. The sensing Hamiltonian
$H_0(\boldsymbol\theta)$ remains time independent. At a fixed operating point $\boldsymbol\theta_{0}$, define the Hermitian local
generators
\begin{align}
    K_{i}
    &:=-i\left.
      \frac{\partial U_{\boldsymbol\theta}(T)^{\dagger}}
           {\partial\theta_{i}}
      U_{\boldsymbol\theta}(T)
      \right|_{\boldsymbol\theta_{0}}
      =iU_{\boldsymbol\theta_{0}}(T)^{\dagger}
      \left.\frac{\partial U_{\boldsymbol\theta}(T)}
      {\partial\theta_{i}}\right|_{\boldsymbol\theta_{0}}
      \nonumber\\
    &=\int_{0}^{T}U_{\boldsymbol\theta_{0}}(s)^{\dagger}
      \left.\frac{\partial H_{0}(\boldsymbol\theta)}
      {\partial\theta_{i}}\right|_{\boldsymbol\theta_{0}}
      U_{\boldsymbol\theta_{0}}(s)\,\mathrm ds.
    \label{eq:local-Hamiltonian-generators}
\end{align}
Thus the relevant generator is generally an interaction-picture time average.
The familiar relation $K_{i}=T\,\partial_{i}H_{0}$ holds only when the signal
generator commutes with the intervening dynamics, or when control has been used
to engineer that relation.

The derivative can be written as
\begin{equation}
    \ket{\partial_{i}\Psi}
    =-i(K_{i}\otimes I_{R})\ket{\Psi_{\rho}}.
\end{equation}
Note that without control this is simply ($\ket{\partial_{i}\Psi}
    =-iT(G_{i}\otimes I_{R})\ket{\Psi_{\rho}}$).
Next introduce the horizontal tangent vectors
\begin{equation}
    \ket{\ell_{i}}
    :=2\bigl(I-\ket{\Psi_{\rho}}\!\bra{\Psi_{\rho}}\bigr)
      \ket{\partial_{i}\Psi}
    =-2i\bigl[(K_{i}-m_{i})\otimes I_{R}\bigr]\ket{\Psi_{\rho}},
    \label{eq:horizontal-tangent-vectors}
\end{equation}
where $ m_{i}:=\text{Tr}(\rho K_{i})$. Collect the $\ket{\ell_{i}}$ as $L=(\ket{\ell_{1}},\ldots,\ket{\ell_{p}})$. Associate an estimation
vector $\ket{x_{\mu}}$ with each parameter and set
$X=(\ket{x_{1}},\ldots,\ket{x_{p}})$. {\color{black}
 Define
\begin{equation}
    M_{ij}(\rho):=\text{Tr}(\rho K_{i}K_{j}),
    \qquad
    \ket{d_{i}}:=-2i(K_{i}\otimes I_{R})\ket{\Psi_{\rho}},
\end{equation}
and set
$\mathsf D=(\ket{d_{1}},\ldots,\ket{d_{p}})$. Recalling Eq.~\eqref{eq:horizontal-tangent-vectors}, we then have $\braket{\Psi_{\rho}|d_i}=-2i\text{Tr}[K_i\rho]=-2im_i$ and $\braket{d_i|d_j}=4M_{ij}(\rho)$. 
Since $X^{\dagger}\ket{\Psi_{\rho}}=0$, the centered and uncentered tangents give
the same cross constraints, i.e.~$X^{\dagger}L=X^{\dagger}D$ (this follows as $X^\dagger\ket{l_i}=X^\dagger \ket{d_i}$). The constraints $\operatorname{Re}(X^{\dagger}L)=I_{p}$ and $\operatorname{Im}(X^{\dagger}X)=0$ therefore imply that we can write
\begin{equation}
    X^{\dagger}\mathsf D=I_{p}+iC,
    \qquad
    X^{\dagger}X=V,
    \label{eq:Gram-variables-parameters}
\end{equation}
where $C\in\mathbb R^{p\times p}$ and
$V=V^{\mathsf T}\in\mathbb R^{p\times p}$.

Putting all of this together and constructing the Gram matrix of 
\begin{equation}
    \bigl\{\ket{\Psi_{\rho}},\ket{d_{1}},\ldots,\ket{d_{p}},
    \ket{x_{1}},\ldots,\ket{x_{p}}\bigr\},
\end{equation}
we can write Matsumoto's bound as
\begin{equation}
\begin{aligned}
    C_{\mathrm{att}}(W\mid\rho)
    ={}&\min_{V,C}\ \text{Tr}\!\left[W V\right]\\
    \text{subject to }{}&V=V^T\in\mathbb{R}^{p\times p},\\
    &C\in\mathbb{R}^{p\times p}\\
    &\ \begin{pmatrix}
        1 & -2i\,m(\rho)^{\mathsf T} & 0\\
        2i\,m(\rho) & 4M(\rho) & I_{p}-iC^{\mathsf T}\\
        0 & I_{p}+iC & V
    \end{pmatrix}\succeq0\;.
\end{aligned}
\end{equation}
Note that Matsumoto's original version of this bound appears in a different (mathematically equivalent) form.
}



{\color{black}

The optimisation of Matsumoto's bound over all probe states was then presented in Ref.~\cite{gorecki2020optimal}. Here we rewrite this optimisation in a slightly different format that is closer in spirit to a recent optimisation over probe states introduced by  Hayashi and Ouyang~\cite{HayashiOuyang2024}. The key observation is that, for the purification $\ket{\Psi_{\rho}}$,
\begin{equation}
    m_i(\rho)
    =
    \operatorname{Tr}(\rho K_i),
    \qquad
    M_{ij}(\rho)
    =
    \operatorname{Tr}(\rho K_iK_j),
\end{equation}
so the Gram matrix of the state, its tangent vectors, and the estimation
vectors depends on the purification only through the reduced sensor state
$\rho$.  This leads directly to the following exact semidefinite program (which again is mathematically equivalent to that of Ref.~\cite{gorecki2020optimal}):

\begin{proposition}
\label{prop:exact-pure-output-SDP}
For a unitary channel with an arbitrary pure system--ancilla probe, the exact
single-copy locally attainable weighted covariance is
\begin{equation}
\begin{aligned}
    C_{\mathrm{att}}^{\star}(W)
    ={}&\min_{\rho,V,C}\ \text{Tr}(WV)\\
    \text{subject to }{}&\rho\succeq0,
    \qquad \text{Tr}\rho=1,\\
    &V=V^{\mathsf T}\in\mathbb R^{p\times p},
    \qquad C\in\mathbb R^{p\times p},\\
    &
    \begin{pmatrix}
        1 & -2i\,m(\rho)^{\mathsf T} & 0\\
        2i\,m(\rho) & 4M(\rho) & I_{p}-iC^{\mathsf T}\\
        0 & I_{p}+iC & V
    \end{pmatrix}\succeq0.
\end{aligned}
\label{eq:exact-pure-output-SDP}
\end{equation}
The optimal physical probe is any purification of $\rho^{\star}$, and an ancilla of dimension $\text{rank}(\rho^{\star})$ is sufficient.  The controlled
propagator, and hence the local generators $K_i$, are fixed in this SDP; an
optimization over admissible control waveforms is a separate outer design
problem.
\end{proposition}


The above semidefinite program fixes the local generators and optimizes the
probe and measurement. Furthermore, Ref.~\cite{gorecki2020optimal} proves that, at the null operating point of Eq.~\eqref{eq:null-point-linearization}, the remaining outer
optimization over parameter-independent controls is unnecessary. Strictly speaking the theorems regarding the lack of need for control in Ref.~\cite{gorecki2020optimal} only refer to a specific class of protocols, hence we state the main idea as propositions here and provide an alternative proof. We define a
\emph{control-free} protocol as one that may use arbitrary parameter-independent state
preparation before the sensing interval, arbitrary passive ancillas, classical
randomization, and an arbitrary joint POVM after the sensing interval, but no
operation is applied while the unknown Hamiltonian acts. Here passive ancillas refers to ancilla modes that can be acted on before and after the sensing evolution but not during. We define dynamic control as time dependent control acting during the sensing interval. Under this definition, we have the following proposition:
\begin{proposition}
\label{prop:controlfree}[Ref.~\cite{gorecki2020optimal}]
    A control-free protocol can achieve the same MSE in estimating the unknown parameters in Eq.~\eqref{eq:null-point-linearization} as any protocol with dynamic control.
\end{proposition}
A rigorous proof of this proposition is provided in Appendix~\ref{apen:prooftheoremnocontrol}. The intuition is that local estimation depends only on the first-order response to the unknown parameters. Close to the null operating point considered here, dynamical control simply averages different unitary conjugations of the parameter generators, and this average can be reproduced by randomizing the probe preparation and final measurement, without applying control during the sensing evolution. This simplifies any experimental implementation.


}

\subsection{Multifunction estimation}
\label{subsec:multifun}

The extension from parameter estimation to a vector of functions is
particularly simple at the level of local unbiasedness.  Let
\begin{equation}
    \boldsymbol f(\boldsymbol\theta)
    =
    (f_1,\ldots,f_r)^{\mathsf T},
\end{equation}
with Jacobian $A$ defined in Eq.~\eqref{eq:function-Jacobian}.  We now
introduce $r$ estimation vectors,
\begin{equation}
    X=(\ket{x_1},\ldots,\ket{x_r}),
\end{equation}
while retaining the same $p$ physical tangent vectors $L=(\ket{\ell_{1}},\ldots,\ket{\ell_{p}})$ of the underlying
Hamiltonian model.  Local unbiasedness becomes
\begin{equation}
    X^\dagger\ket{\Psi_\rho}=0,
    \qquad
    \operatorname{Re}(X^\dagger L)=A,
    \label{eq:function-estimation-vectors}
\end{equation}
together with the same measurement-realizability condition
\begin{equation}
    \operatorname{Im}(X^\dagger X)=0.
\end{equation}
Thus the ordinary parameter-estimation problem is recovered by the
replacement
\begin{equation}
    r=p,
    \qquad
    A=I_p.
\end{equation}

These observations will allow us to carry the pure-state multiparameter
framework directly over to the estimation of several functions.  In
particular, the exact function-estimation SDP derived below is obtained from
the parameter-estimation SDP by replacing the local-unbiasedness block
$I_p$ by the Jacobian $A$ and replacing the $p$ estimation vectors by $r$
function-estimation vectors.
}



\section{Single function estimation}
\label{sec:singlefun}
This section is designed to first provide some intuition as to what resources (controls, ancilla qubits, etc) are required for optimal multifunction estimation. For example, consider the single-qubit Hamiltonian
\begin{equation}
    H=\theta_xX+\theta_yY+\theta_zZ\;.
\end{equation}
It is well known that no single-qubit probe can learn all three parameters simultaneously. However, a Bell pair can~\cite{fujiwara2001estimation,childs2000quantum}. Therefore, ancilla qubits will in general be required for optimal multifunction estimation.

Similarly, it is natural to ask whether control is necessary for optimal parameter estimation. This has been stated previously in literature, see e.g.~Refs.~\cite{yuan2015optimal,yuan2016sequential}, and also is a topic of great interest in Hamiltonian learning~\cite{dutkiewicz2024advantage,de2026learning,shin2026heisenberg}. Even with ideal evolution under time-independent generators, control can be necessary~\cite{yuan2015optimal,yuan2016sequential}. As a simple example, consider the Hamiltonian
\begin{equation}
\label{HamYuan}
    H=B(\cos(x)X+\sin(x)Z)\;.
\end{equation}
The QFI (for estimating $x$) is given by $\QFI=4\sin^2(BT)$~\cite{yuan2016sequential}. The key point here is that for non-zero $B$ the Hamiltonian does not commute with its derivative with respect to $x$. This is why control is necessary.

The necessity of control makes it difficult to optimise over all control schemes. However, one might hope that the conditions assumed in Eq.~\eqref{eq:null-point-linearization}, may eliminate the need for control. Indeed the assumption, $\theta_i\to0$ ensures that control required to stay close to an ideal operating point can be neglected. Operating at the null-operating point ensures that the Hamiltonian in Eq.~\eqref{HamYuan} becomes
\begin{equation}
\begin{split}
     H \approx BxZ+O(x^2)\;, 
\end{split}
\end{equation}
Under the assumption $x^2\ll x$, this is a well-studied Hamiltonian, for which the ultimate achievable precision can be achieved without requiring control. Specifically, we can linearize around an operating point $x_0=0$. Under this condition the effective $B$ is small such that the QFI scales as $\QFI=4B^2T^2$. This simple example suggests that control may not always be necessary for single function estimation. Indeed, it has recently been demonstrated that time-independent control can optimally estimate a single function~\cite{abbasgholinejad2026error}, which, under the assumptions of this work (Eq.~\eqref{eq:null-point-linearization}), implies  that control is not necessary. Note that this is to be expected from Proposition~\ref{prop:controlfree} and Ref.~\cite{gorecki2020optimal}. The following simple examples provide some intuition for why this is the case.

\subsection{Example - Control may not always be necessary for function estimation}
\label{sec:controlfunction}
Consider the Hamiltonian
\begin{equation}
    H=\theta_1Z_1+\theta_2Z_2\;.
\end{equation}
Suppose we are interested in estimating $f=\theta_1+\theta_2/2$. From Ref.~\cite{eldredge2018optimal}, we know that there exists a protocol that has
\begin{equation}
    \text{Var}(\hat{f})=\frac{||\alpha||_\infty^2}{4T^2}=\frac{1}{4T^2}\;,
\end{equation}
as $\alpha=(1,1/2)$ for this example. We now demonstrate that control is not needed to achieve this. Consider the state
\begin{equation}
    \ket{\psi}=\sqrt{\frac38}\ket{00}+\sqrt{\frac18}\ket{01}+\sqrt{\frac18}\ket{10}+\sqrt{\frac38}\ket{11}\;.
\end{equation}
This picks up a phase 
\begin{equation}
\begin{split}
    \ket{\psi}=&\sqrt{\frac38}\mathrm{e}^{-iT(\theta_1+\theta_2)}\ket{00}+\sqrt{\frac18}\mathrm{e}^{-iT(\theta_1-\theta_2)}\ket{01}\\
    &+\sqrt{\frac18}\mathrm{e}^{-iT(-\theta_1+\theta_2)}\ket{10}+\sqrt{\frac38}\mathrm{e}^{iT(\theta_1+\theta_2)}\ket{11}\;.
\end{split}
\end{equation}
Then measure in the basis
\begin{equation}
\begin{split}
        \ket{m_\pm}=\frac{1}{\sqrt{2}}\bigg[&\sqrt{\frac38}(1\pm i)\ket{00}+\sqrt{\frac18}(1\pm i)\ket{01}\\&+\sqrt{\frac18}(1\mp i)\ket{10}+\sqrt{\frac38}(1\mp i)\ket{11}\bigg]\;.
\end{split}
\end{equation}
Exactly at $\theta_1=\theta_2=0$, we have $p_\pm=1/2$.
For $\nu$ independent repetitions, the observed fraction of
$+$ outcomes therefore has variance
$p_+(1-p_+)/\nu=1/(4\nu)$.
To first order in $\theta_1,\theta_2$ we have
\begin{equation}
    p_\pm=\frac12\mp T(\theta_1+\frac{\theta_2}{2})\;.
\end{equation}
Therefore $(p_--p_+)/2T$ is an unbiased estimate of the function of interest with variance $1/(4\nu T^2).$ An extension of this result with $N$ qubits is presented in appendix~\ref{apen:singlefunnocont}. Note that control-free optimal function estimation has been observed before in Refs.~\cite{eldredge2018optimal,abbasgholinejad2026error}.

\subsection{Dynamic control is not necessary for optimal single function estimation}
\label{subsec:dynamiccont1fun}
We now demonstrate that, under the assumptions of this work (Eq.~\eqref{eq:null-point-linearization}), dynamic control is not necessary for optimal single-function estimation~\cite{abbasgholinejad2026error}. From Ref.~\cite{Abbasgholinejad2026} we know that the optimal attainable precision for estimating $f=\alpha\cdot\theta$ given access to the Hamiltonian in Eq.\eqref{eq:null-point-linearization} is given by Eq.~\eqref{eq:scalar-function-bound}. Assume we have found the vector $\beta^*$ which solves this optimisation problem in Eq.~\eqref{eq:scalar-function-bound} and gives a value $\gamma^*$. This means that the generator
\begin{equation}
    G_{\beta^*}=\sum_i\beta^*_iG_i\;
\end{equation}
has semi-norm $1/\gamma^*$. 

 Therefore, there exist two density matrices such that
 \begin{equation}
 \label{eq:seminorm}
     \text{Tr}[(\rho_+-\rho_-)G_{\beta^*}]=\sum_i\text{Tr}[(\rho_+-\rho_-)\beta^*_iG_i]=1/\gamma^*\;.
 \end{equation}
 From the Karush-Kuhn-Tucker (KKT) conditions\footnote{
Writing the objective as $F$, there exists 
$g\in\partial F(\beta^*)$ satisfying $g=\eta\alpha$
for some scalar $\eta$.
}, we can choose $\rho_\pm$ such that
 \begin{equation}
     \text{Tr}[(\rho_+-\rho_-)G_i]=\alpha_i/\gamma^*\;.
 \end{equation}
 Taking the dot product with $\beta$ on both sides recovers Eq.~\eqref{eq:seminorm}. We can purify $\rho_\pm$ as $\ket{\phi_\pm}$ using ancilla such that
  \begin{equation}
     \bra{\phi_+}G_i\ket{\phi_+}-\bra{\phi_-}G_i\ket{\phi_-}=\alpha_i/\gamma^*\;.
 \end{equation}
 
 Then prepare the state 
 \begin{equation}
     \ket{\psi}=\frac1{\sqrt{2}}(\ket{\phi_+}+\ket{\phi_-})\;.
 \end{equation}
 Locally, the state evolves to
 \begin{equation}
   \ket{\psi(t)}=  \ket{\psi}-iTH(\theta)\ket{\psi}+O(T^2\theta^2)\;.
 \end{equation}
We then measure in the basis
\begin{equation}
\begin{split}
        \ket{m_+}&=\frac{1}{2}((1+i)\ket{\phi_+}+(1-i)\ket{\phi_-})),\\
        \ket{m_-}&=\frac{1}{2}((1-i)\ket{\phi_+}+(1+i)\ket{\phi_-})\;.
\end{split}
\end{equation}
For simplicity we define
\begin{equation}
    E_\pm=\bra{\phi_\pm}H\ket{\phi_\pm}\;,
\end{equation}
 such that
 \begin{equation}
 \begin{split}
         p_+=| \braket{\psi(T)|m_+}|^2&=\frac{1}{2}-\frac{T}{2}\left(E_+-E_-\right)+O(T^2\theta^2)\\&=\frac{1}{2}-\frac{T}{2}\left(\alpha\cdot\theta/\gamma^*\right)+O(T^2\theta^2)\;.
 \end{split}
 \end{equation}
 Similarly 
  \begin{equation}
  \begin{split}
          p_-=| \braket{\psi(T)|m_+}|^2&=\frac{1}{2}+\frac{T}{2}\left(E_+-E_-\right)+O(T^2\theta^2)\\&=\frac{1}{2}+\frac{T}{2}\left(\alpha\cdot\theta/\gamma^*\right)+O(T^2\theta^2)\;.
  \end{split}
 \end{equation}
 We can therefore use the estimator $(p_--p_+)\gamma^*/(T)$ to achieve the optimal variance. An explicit construction for a commuting Hamiltonian is presented in Appendix~\ref{apen:singlefunnocont}.

 Observe that this result explicitly requires $T\theta_i\ll1$, emphasising the importance of working in the local estimation regime. For one of the examples considered below, we construct a finite-resource estimation protocol that does not require $T\theta_i \ll 1$ and achieves a mean-square error within a constant factor of the locally attainable optimum. The protocol uses coherent phase estimation with noiseless quantum memories and known gates between free sensing intervals. It therefore uses time-dependent control and does not establish control-free attainability in the global estimation setting.

\section{Multifunction Hamiltonian estimation}
\label{sec:Hamiltonian-and-function-estimation}
We now present our main results on multifunction estimation under the assumptions of Eq.~\eqref{eq:null-point-linearization}. In Section~\ref{subsec:from-parameters-to-functions} we extend the results of Ref.~\cite{gorecki2020optimal} to multifunction estimation, providing optimal protocols. In Section~\ref{sec:displacements} we consider optimal protocols for estimating functions of displacements with Gaussian systems.

\subsection{Ultimate limit of estimating multiple functions of Hamiltonian parameters}
\label{subsec:from-parameters-to-functions}
Having established an attainable bound that applies to multiparameter Hamiltonian estimation, we now seek to apply this bound to estimating multiple functions simultaneously. We return to the problem setting of Section~\ref{subsec:problem}. Local unbiasedness now requires the conditions in Eq.~\eqref{eq:function-local-unbiasedness} to be satisfied.
Thus the direct local formulation is ordinary parameter estimation with the
identity derivative constraint replaced by $A$. The equivalent QCRB states
\begin{equation}
    V_{\boldsymbol f}
    \succeq\frac{1}{\nu}AJ^{-1}A^{\mathsf T}.
    \label{eq:function-SLD-bound}
\end{equation}
If $J$ is singular, use its Moore--Penrose inverse and require
$Av=0$ for every $v\in\ker J$; otherwise at least one target changes along an
unobservable direction. Note that this bound can be attainable, even if the QCRB for the original parameters is not attainable.

Nevertheless, the bound above is not necessarily attainable. As such we use the extension of Matsumoto's bound to function estimation.

\begin{theorem}
\label{prop:exact-function-SDP}
For a positive weight matrix $W\in\mathbb R^{r\times r}$, the exact locally
attainable single-copy weighted covariance is
\begin{equation}
\begin{aligned}
    C_{f}^{\star}(W)
    ={}&\min_{\rho,V,C}\ \text{Tr}(WV)\\
    \text{subject to }{}&\rho\succeq0,
    \qquad \text{Tr}\rho=1,\\
    &V=V^{\mathsf T}\in\mathbb R^{r\times r},
    \qquad C\in\mathbb R^{r\times p},\\
    &
    \begin{pmatrix}
        1 & -2i\,m(\rho)^{\mathsf T} & 0\\
        2i\,m(\rho) & 4M(\rho) & A^{\mathsf T}-iC^{\mathsf T}\\
        0 & A+iC & V
    \end{pmatrix}\succeq0.
\end{aligned}
\label{eq:exact-function-SDP}
\end{equation}
For $A=I_{p}$, this reduces to ordinary parameter estimation.
\end{theorem}
This is proved in Appendix~\ref{apen:proofmultifun}. This bound provides the ultimate attainable precision in multifunction estimation and constitutes one of our main results.

To recover a measurement that saturates this bound, factor the optimal block matrix as a Gram matrix and
obtain the vectors $\ket{x_{\mu}}$.  Since
$X^{\dagger}X=V$ is real, Matsumoto's constructive real-span argument produces
an orthonormal basis $\{\ket{b_{x}}\}$, possibly on a Naimark extension, and
real offsets $\delta f_{\mu}(x)$ satisfying
\begin{equation}
    \ket{x_{\mu}}
    =\sum_{x}\delta f_{\mu}(x)
      \ket{b_{x}}\!\bra{b_{x}}\ket{\Psi_{\rho}}.
\end{equation}
Measure $\Pi_{x}=\ket{b_{x}}\!\bra{b_{x}}$ and return
\begin{equation}
    \hat{\boldsymbol f}(x)
    =f(\boldsymbol\theta_{0})+\delta\boldsymbol f(x).
\end{equation}
This realizes the SDP covariance. The bound is exactly attainable locally at the null-point.
For the linearized Hamiltonian, a sufficient condition for expanding
the residual evolution about this point is $T\|\sum_i(\theta_i-\theta_{0,i})G_i\|_{\mathrm s}\ll1$.
This condition is not always necessary, see examples in  Section~\ref{sec:function-examples}. The justification for this assumption is discussed in appendix~\ref{apen:global}.

We now introduce our second main result as the following theorem that extends the control-free results of Ref.~\cite{gorecki2020optimal} to the multifunction setting.
\begin{theorem}
\label{prop:controlfree2}
    A control-free protocol can achieve the same MSE in estimating the unknown functions in Eq.~\eqref{eq:exact-function-SDP} as any protocol with dynamic control.
\end{theorem}
This is proven in Appendix~\ref{apen:prooftheoremnocontrol}. This theorem implies that the above bound is truly optimal when we set $K_i=TG_i$. We stress that this applies only under the assumptions of Eq.~\eqref{eq:null-point-linearization}.

\paragraph{Protocol attaining the optimum.}
Solve Eq.~\eqref{eq:exact-function-SDP} and let
$(\rho^\star,V^\star,C^\star)$ be an optimizer.  Purify $\rho^\star$ to
$\ket{\Psi_{\rho^\star}}_{SR}$, evolve $S$ freely for time $T$ under
$H_0(\boldsymbol\theta)$, and factor the optimal block matrix as a Gram matrix
to obtain Matsumoto estimation vectors $\ket{x_\mu}$.  Because
$X^\dagger X=V^\star$ is real, Matsumoto's real-span construction gives a POVM
$\{\Pi_x\}$ and real offsets $\delta\boldsymbol f(x)$ such that measuring
$\{\Pi_x\}$ and reporting
\begin{equation}
    \widehat{\boldsymbol f}(x)
    =f(\boldsymbol\theta_0)+\delta\boldsymbol f(x)
\end{equation}
attains $V^\star$.  Repeating the experiment $\nu$ times and averaging divides
the covariance by $\nu$.  There is no operation during any sensing interval.

\subsection{Estimating multiple functions of displacements with Gaussian systems}
\label{sec:displacements}
We extend the results of Ref.~\cite{ChangGenoniAlbarelli2026} to include finding the optimal Gaussian probe state for multifunction estimation in Appendix~\ref{app:gaussian-functions}. Specifically, in Appendices~\ref{apen:gaussHCRB} and ~\ref{apen:Gaussfun} respectively, we restate the Gaussian HCRB and its extension to estimating multiple functions from Ref.~\cite{ChangGenoniAlbarelli2026}. In Appendix~\ref{apen:optimalGauss} we discuss how to extend these results to include an optimisation over all Gaussian input states. Here we state one particularly important result that arises from this Gaussian framework.

For an $n$-mode bosonic sensor, let $R_S=(q_1,p_1,\ldots,q_n,p_n)^{\mathsf T}$, with
$[R_{S,a},R_{S,b}]=i\Omega_{S,ab}$, where 
$\Omega=\bigoplus_{j=1}^n
\left(\begin{smallmatrix}0&1\\-1&0\end{smallmatrix}\right)$. Define the corresponding covariance matrix as $\sigma_{S,ab}=\langle\{\Delta R_{S,a},\Delta R_{S,b}\}\rangle$,
so that vacuum has $\sigma_S=I_{2n}$. Defining $b_i$ as a $2n$-dimensional vector, the sensing Hamiltonian is
\begin{equation}
 H(\theta)=\sum_{i=1}^p\theta_i (b_i^{\mathsf T}R_S)\;.
 \label{eq:gaussian-linear-Hamiltonian}
\end{equation}
At the null operating point, the local generators are
$K_i=T b_i^{\mathsf T}R_S$. Changing the first moment of the input state does not change the estimation performance, hence an optimal probe can be chosen with zero mean. Writing $\sigma_S$
for its reduced sensing covariance  and defining
\begin{equation}
     B=\begin{pmatrix}
 b_1^{\mathsf T}\\ \vdots\\b_p^{\mathsf T}
 \end{pmatrix}
\end{equation}
gives
\begin{equation}
 m(\rho)=0,\qquad
 M(\rho)=\frac{T^2}{2}B(\sigma_S+i\Omega_S)B^{\mathsf T}.
\end{equation}
This allows us to express the multifunction estimation SDP in Theorem~\ref{prop:exact-function-SDP} in the following simple form for this problem: 
\begin{proposition}
\label{prop:displacement}
For the Hamiltonian in Eq.~\eqref{eq:gaussian-linear-Hamiltonian}, with total mean photon number over all sensor modes at most $E$,
the optimal single-copy locally attainable cost for a fixed sensing time $T$ is
\begin{equation}
\begin{aligned}
 C_f^\star(W;E)={}&
 \min_{\sigma_S,V,C}\operatorname{Tr}(WV)\\
 \text{subject to }{}&
 \sigma_S=\sigma_S^{\mathsf T}
 \in\mathbb R^{2n\times2n},\\
 &\sigma_S+i\Omega_S\succeq0,\\
 &\operatorname{Tr}\sigma_S\le2n+4E,\\
 &V=V^{\mathsf T}\in\mathbb R^{r\times r},
 \quad C\in\mathbb R^{r\times p},\\
 &\begin{pmatrix}
 2T^2B(\sigma_S+i\Omega_S)B^{\mathsf T}
 &A^{\mathsf T}-iC^{\mathsf T}\\
 A+iC&V
 \end{pmatrix}\succeq0.
\end{aligned}
\label{eq:gaussian-displacement-probe-SDP}
\end{equation}
A pure Gaussian sensor--ancilla probe attains the optimum. 
\end{proposition}

\section{Examples}
\label{sec:function-examples}

We now illustrate the distinction between individually optimal scalar-function
bounds and the exact jointly attainable precision.  Our first two examples consider $N$ and two qubits respectively, and showcase different types of incompatibility. We then construct a scalable family for which the gap
between the exact multifunction optimum and several previously considered
strategies grows with the network size. Finally, we present a Gaussian example in Section~\ref{sec:gaussian-displacement-example}. In all of these examples, we leverage Theorem~\ref{prop:controlfree2} to restrict the optimisation to over that of the probe state and measurement only.

\subsection{A simple two-function example}
\label{sec:three-sensor-example}
We first present an example where our new bound provides us with a protocol that outperforms existing multifunction estimation protocols~\cite{rubio2020quantum,bringewatt2021protocols}. It is also worth noting that for this example, the naive multiparameter extension of the bound in Eq.~\eqref{eq:single-parameter-CRB} (Eq.~\eqref{eq:componentwise-Boixo-chain}) is not attainable. Consider $N$ qubit sensors evolving under
\begin{equation}
H(\boldsymbol\theta)
=\sum_{i=1}^{N}\theta_i Z_i
\end{equation}
for an interrogation time $T$.  We wish to estimate the two linear functions
\begin{equation}
f_1
=\sum_{i=1}^{N-1}\theta_i+\theta_N,
\qquad
f_2
=
\sum_{i=1}^{N-1}\theta_i-\theta_N\;,
\label{eq:three-sensor-functions}
\end{equation}
with equal weight matrix $W=I_2$.  Their Jacobian is
\begin{equation}
A
=
\begin{pmatrix}
1&1&...&1\\
1&1&...&-1
\end{pmatrix}.
\end{equation}

If the two functions were estimated separately, the scalar semi-norm-based bound for
each can be saturated.  For $f_1$, the state
\begin{equation}
\ket{\psi_1}
=
\frac{\ket{0}^{\otimes N}+\ket{1}^{\otimes N}}{\sqrt2}
\end{equation}
achieves a variance of $\Var(\hat f_1)
=
\frac{1}{4T^2}$
Similarly,
\begin{equation}
\ket{\psi_2}
=
\frac{\ket{0}^{\otimes N-1}\ket{1}+\ket{1}^{\otimes N-1}\ket{0}}{\sqrt2}
\end{equation}
achieves $\Var(\hat f_2)= \frac{1}{4T^2}$. Naively combining these two independently attainable scalar bounds would suggest
\begin{equation}
\Tr V_f
\stackrel{?}{=}
\frac{1}{2T^2}.
\label{eq:naive-three-boixo}
\end{equation}
However, this value is not jointly attainable.

To see this, introduce the alternative coordinates
\begin{equation}
s
:=
\frac{f_1+f_2}{2}
=
\sum_{i=1}^{N-1}\theta_i,
\qquad
t
:=
\frac{f_1-f_2}{2}
=
\theta_N.
\label{eq:three-sensor-st}
\end{equation}
Any locally unbiased estimators $\hat f_1,\hat f_2$ therefore define locally
unbiased estimators
\begin{equation}
\hat s
=
\frac{\hat f_1+\hat f_2}{2},
\qquad
\hat t
=
\frac{\hat f_1-\hat f_2}{2}.
\end{equation}
The scalar bounds for $s$ and $t$ give
\begin{equation}
\Var(\hat s)
\geq
\frac{1}{4T^2},
\qquad
\Var(\hat t)
\geq
\frac{1}{4T^2}.
\end{equation}
Using
\begin{align}
\Var(\hat f_1)+\Var(\hat f_2)
&=
\Var(\hat s+\hat t)
+
\Var(\hat s-\hat t)
\nonumber\\
&=
2\Var(\hat s)+2\Var(\hat t),
\end{align}
we obtain the jointly valid lower bound
\begin{equation}
\Var(\hat f_1)+\Var(\hat f_2)
\geq
\frac{1}{T^2}.
\label{eq:three-sensor-lower-bound}
\end{equation}

This value is attainable, and matches our SDP bound.  Consider
\begin{equation}
\ket{\psi^\star}
=
\frac{\ket{0}^{\otimes N-1}+\ket{1}^{\otimes N-1}}{\sqrt2}
\otimes
\frac{\ket{0}+\ket{1}}{\sqrt2}\;.
\label{eq:three-sensor-optimal-state}
\end{equation}
The first factor optimally estimates
$s=\sum_{i=1}^{N-1}\theta_i$, while the second optimally estimates
$t=\theta_N$.  Both are sensed in parallel for the full interrogation time.
Hence
\begin{equation}
\Var(\hat s)
=
\Var(\hat t)
=
\frac{1}{4T^2},
\end{equation}
which gives
\begin{equation}
V_f^\star
=
\frac{1}{2T^2}I_2,
\qquad
C_f^\star(I_2)
=
\frac{1}{T^2}.
\label{eq:three-sensor-optimum}
\end{equation}

This example is noteworthy because all physical generators commute,
\begin{equation}
[Z_i,Z_j]=0.
\end{equation}
The failure of the two individual scalar bounds to be jointly attainable is
therefore not caused by measurement incompatibility.  Instead, the states that
maximize the sensitivity to $f_1$ and $f_2$ are different.  The exact
multifunction optimum chooses a different basis of the target-function
space, namely $(s,t)$, for which both directions can be sensed optimally in
parallel.

We now compare to the optimal sequential multifunction estimation protocol of Ref.~\cite{bringewatt2021protocols}. For this example, the optimal sequential approach is to estimate the two functions $f_1$ and $f_2$, which gives a total variance of $C_f=2/T^2$, a factor of two worse than our optimal protocol. For $N\geq4$, the variance given by the sensor symmetric protocol of Ref.~\cite{rubio2020quantum} is (see Appendix~\ref{app:symmetric-two-functions})
\begin{equation}
    C_f=\frac{(\sqrt{2(N^2-2N+2)}+2(N-1))^2}{4N^2T^2}\;.
\end{equation}
It is worth noting that our optimal protocol also offers an advantage over separable sensors acting at each qubit locally. Therefore, for this example, we see a benefit of both entangled sensors and optimized multifunction estimation.

In appendix~\ref{apen:nonasymptEx1} we present a protocol that removes the assumption of all the $\theta_i$ being small, achieving Heisenberg scaling in total time for estimating both functions simultaneously.

\subsection{Two-qubit ``maximal'' trade-off-free local estimation (six parameters)}
\label{example3}

We next present an example where probe incompatibility is not an issue. Nevertheless, the naive multiparameter extension of the bound in Eq.~\eqref{eq:single-parameter-CRB} (see Eq.~\eqref{eq:componentwise-Boixo-chain}) is not attainable. Consider a two-qubit Hamiltonian with six unknown couplings
\begin{equation}
H(\boldsymbol\theta)=\sum_{k=1}^6 \theta_k\,h_k,\qquad
U(\boldsymbol\theta)=e^{-iTH(\boldsymbol\theta)} ,
\end{equation}
where (with $X,Y,Z$ the Pauli matrices and $I$ the $2\times2$ identity)
\begin{align}
\label{eq:ham6}
h_1&=\frac{1}{2}(X_1-X_2), \quad
&h_2&=\frac{1}{2}(Y_1+Y_2), \nonumber\\
h_3&=\frac{1}{2}(Z_1+Z_2), \quad
&h_4&=\frac{1}{2}(X_1Z_2+Z_1X_2), \nonumber\\
h_5&=\frac{1}{2}(X_1Y_2+Y_1X_2), \quad
&h_6&=\frac{1}{2}(Y_1Z_2-Z_1Y_2).
\end{align}
We choose the Bell probe
\begin{equation}
\ket{\psi_0}=\ket{\Phi^-}:=\frac{\ket{00}-\ket{11}}{\sqrt2}.
\end{equation}

At the operating point $\boldsymbol\theta=\mathbf 0$, the pure-state derivatives are
\begin{equation}
\partial_{\theta_k}\ket{\psi(\boldsymbol\theta)}\big|_{\mathbf 0}
=-iT\,h_k\ket{\psi_0},
\end{equation}
and one checks that $\bra{\psi_0}h_k\ket{\psi_0}=0$ for all $k$, and moreover
\begin{align}
\label{eq:bellorth}
h_1\ket{\Phi^-}&=-\ket{\Psi^-}, & h_6\ket{\Phi^-}&=-i\ket{\Psi^-},\nonumber\\
h_4\ket{\Phi^-}&=\ket{\Psi^+}, & h_2\ket{\Phi^-}&= i\ket{\Psi^+},\nonumber\\
h_3\ket{\Phi^-}&=\ket{\Phi^+}, & h_5\ket{\Phi^-}&= i\ket{\Phi^+},
\end{align}
where $\ket{\Phi^+}=(\ket{00}+\ket{11})/\sqrt2$ and
$\ket{\Psi^\pm}=(\ket{01}\pm\ket{10})/\sqrt2$. At $\boldsymbol\theta=\mathbf 0$ (and using $\bra{\psi_0}h_k\ket{\psi_0}=0$),
\begin{equation}
\mathcal{J}_{\text{Q},kl}(\mathbf 0)=4T^2\,\Re\!\big(\bra{\psi_0}h_k h_l\ket{\psi_0}\big)
=4T^2\,\delta_{kl}.
\end{equation}
So the QFI matrix is proportional to the identity: all six parameters have identical local QFI
and there are no QFI cross-terms. 

The important point here is that probe incompatibility is not an issue: Each generator $h_k$ has eigenvalue range $\lambda_{\max}-\lambda_{\min}=2$, hence
$\mathcal J_{\text{Q},kk}(\mathbf 0)=4T^2$ saturates the single-parameter bound
for every $k$ simultaneously. Note however, that measurement incompatibility is still an issue, where the nonzero imaginary covariances
$\text{Im}\bra{\psi_0}h_kh_l\ket{\psi_0}\propto \bra{\psi_0}[h_k,h_l]\ket{\psi_0}$
encode incompatibility of the associated SLD operators.

\subsubsection{Estimating linear combinations (e.g.\ $\theta_1\pm\theta_2$)}

While measurement incompatibility prevents the simultaneous saturation of the QCRB for all six parameters, we can use this example to construct several simple linear functions that can be simultaneously estimated in an optimal manner. If one reparametrizes to $f=A\boldsymbol\theta$ (linear combinations), the Jacobian is $A_{\mu,i}=\partial f_\mu/\partial\theta_i$ (see Eq.~\eqref{eq:function-Jacobian}), and
the QFI matrix transforms as a metric (assuming the transformation is invertible):
\begin{equation}
\mathcal{J}_{\text{Q}}^{(f)} = (A^{-1})^{\mathsf T} \mathcal{J}_{\text{Q}} A^{-1}\;.
\end{equation}
The covariance with which $f$ can be estimated (see Eq.~\eqref{eq:varf}) is then bounded as $V_f\geq A(\mathcal{J}_{\text{Q}})^{-1}A^T$.

For example, assume that all the $\theta_i$ are promised to vanish except for $\theta_1$ and $\theta_2$. For estimating the functions $f_1=\theta_1+\theta_2$ and $f_2=\theta_1-\theta_2$, we have
\begin{equation}
    A=\begin{pmatrix}
        1&1\\1&-1
    \end{pmatrix}\;.
\end{equation}
Equivalently, the same physical Hamiltonian can be written as
\begin{equation}
\theta_1 h_1+\theta_2 h_2
=f_1\frac{(h_1+h_2)}{2}+f_2 \frac{(h_1-h_2)}{2}\;,
\end{equation}
for which the QFI for the functions of interest can be computed directly. There is no measurement incompatibility in this
two-parameter submodel: Eq.~\eqref{eq:bellorth} gives
$\langle\Phi^-|h_1h_2|\Phi^-\rangle=0$, so the
pure-state compatibility condition is satisfied.
The invertible real reparametrization from
$(\theta_1,\theta_2)$ to $(f_1,f_2)$ preserves this
compatibility. For the Bell probe $\ket{\Phi^-}$ at the null point,
$\QFI=4T^2I_2$, so
\begin{equation}
\QFI^{(f)}=2T^2I_2,
\qquad
V_f^\star=\frac{1}{2T^2}I_2.
\end{equation}
An optimal protocol prepares $\ket{\Phi^-}$, evolves for time $T$,
performs the measurement in Appendix~\ref{apen:QFImeas}, returns
$\hat f_1=\hat\theta_1+\hat\theta_2$ and
$\hat f_2=\hat\theta_1-\hat\theta_2$.


Next, suppose that only $\theta_1,\theta_2,\theta_3$ can be nonzero. Eq.~\eqref{eq:bellorth} shows that
$h_1|\Phi^-\rangle$, $h_2|\Phi^-\rangle$, and
$h_3|\Phi^-\rangle$ are mutually orthogonal, so the
pure-state compatibility condition is satisfied.
Since the Bell probe also maximizes the QFI for each
parameter individually, there is neither measurement
nor probe incompatibility. We now show that this implies that any three linear functions of these parameters can be estimated optimally in the same manner. The same probe and measurement
attain $V_{\boldsymbol\theta}=I_3/(4T^2)$ (Appendix~\ref{apen:QFImeas}). For any
$A\in\mathbb R^{3\times3}$, applying $A$ to these estimates gives
\begin{equation}
V_f^\star=\frac{AA^{\mathsf T}}{4T^2},
\qquad
C_f^\star(W)=\frac{\operatorname{Tr}(WAA^{\mathsf T})}{4T^2}.
\end{equation}
This remains optimal over probe states because
$\|\sum_{i=1}^3v_i h_i\|_{\mathrm s}=2\|v\|$ for every real $v$,
which gives $\QFI\preceq4T^2I_3$ for any probe. This result therefore applies even for non-orthogonal functions.

\subsection{A scalable family of dense global functions}
\label{sec:hadamard-example}
Our next example is a family for which the advantage of exact simultaneous multifunction estimation grows with network size. Consider
\begin{equation}
H(\boldsymbol\theta)
=
\sum_{i=1}^{N}\theta_i Z_i,
\label{eq:hadamard-hamiltonian}
\end{equation}
and let $N=L^2$ where, for simplicity, $L$ is a power of two.  Let
\begin{equation}
h_1,\ldots,h_L
\in
\{\pm1\}^{N}
\end{equation}
be $L$ mutually orthogonal rows of a Walsh--Hadamard matrix, so that
\begin{equation}
h_\mu^{\mathsf T}h_\nu
=
N\delta_{\mu\nu}.
\label{eq:hadamard-orthogonality}
\end{equation}
We wish to estimate the $L=\sqrt N$ functions
\begin{equation}
f_\mu(\boldsymbol\theta)
=
\frac{1}{\sqrt N}
\sum_{i=1}^{N}
h_{\mu i}\theta_i,
\qquad
\mu=1,\ldots,L.
\label{eq:hadamard-functions}
\end{equation}
Thus every target function is a dense global function of all $N$ sensor
parameters.

Define
\begin{equation}
\alpha_\mu
:=
\frac{h_\mu}{\sqrt N}.
\end{equation}
Equation~\eqref{eq:hadamard-orthogonality} implies
\begin{equation}
\alpha_\mu^{\mathsf T}\alpha_\nu
=
\delta_{\mu\nu}.
\end{equation}
If $A$ denotes the $L\times N$ Jacobian whose rows are
$\alpha_\mu^{\mathsf T}$, then
\begin{equation}
AA^{\mathsf T}=I_L.
\label{eq:hadamard-A-isometry}
\end{equation}

For every $h_\mu$, let $\ket{h_\mu}$ denote the computational basis state
whose local $Z_i$ eigenvalues are $h_{\mu i}$, and let $\ket{-h_\mu}$ denote
the complementary state.  Consider the probe
\begin{equation}
\ket{\psi^\star}
=
\frac{1}{\sqrt{2L}}
\sum_{\mu=1}^{L}
\left(
\ket{h_\mu}
+
\ket{-h_\mu}
\right).
\label{eq:hadamard-optimal-state}
\end{equation}
Since
\begin{equation}
H(\boldsymbol\theta)\ket{h_\mu}
=
\left(
\sum_i h_{\mu i}\theta_i
\right)\ket{h_\mu}
=
\sqrt N f_\mu\ket{h_\mu},
\end{equation}
the evolved state is
\begin{equation}
\ket{\psi^\star(T)}
=
\frac{1}{\sqrt{2L}}
\sum_{\mu=1}^{L}
\left(
e^{-iT\sqrt N f_\mu}\ket{h_\mu}
+
e^{iT\sqrt N f_\mu}\ket{-h_\mu}
\right).
\label{eq:hadamard-evolved-state}
\end{equation}
Thus each target function appears as the relative phase of a distinct pair of
orthogonal branches, with all $L$ interferometric pairs present
simultaneously in a single probe.

At the null point,
\begin{equation}
\ket{\partial_\mu\psi^\star}
=
-iT\sqrt{\frac NL}
\frac{
\ket{h_\mu}-\ket{-h_\mu}
}{\sqrt2},
\end{equation}
and these tangent vectors are mutually orthogonal.  Consequently, the QFI
matrix for the functions is
\begin{equation}
\mathcal{J}_\text{Q}^{(f)}
=
4T^2\frac NL I_L=4LT^2 I_L
\end{equation}
and therefore
\begin{equation}
C_f^\star(I_L)
=
\frac{1}{4T^2}.
\label{eq:hadamard-optimum}
\end{equation}
There is no measurement incompatibility and
so the QCRB is attainable. Explicitly, we define
\begin{equation}
\ket{m_{\mu,\pm}}
=\frac{\ket{h_\mu}\pm i\ket{-h_\mu}}{\sqrt2},
\qquad \mu=1,\ldots,L\;,
\end{equation}
and measure with the projectors $\ket{m_{\mu,\pm}}\bra{m_{\mu,\pm}}$.
The outcome
probabilities are
$p_{\mu,\pm}=[1\pm\sin(2T\sqrt N f_\mu)]/(2L)$, giving classical Fisher
information $4NT^2I_L/L=\QFI^{(f)}$ at the null point and attaining
Eq.~\eqref{eq:hadamard-optimum}.

We next show that this value is optimal over all probe states. For any probe state, the
QFI matrix for the original parameters obeys
\begin{equation}
(\QFI)_{ii}
=
4T^2\Var(Z_i)
\leq
4T^2.
\end{equation}
Hence
\begin{equation}
\Tr \QFI
\leq
4NT^2.
\label{eq:trace-QFI-upper-bound}
\end{equation}
Since $AA^{\mathsf T}=I_L$, the function SLD bound satisfies
\begin{equation}
\Tr\left(
A \mathcal{J}_\text{Q}^{-1}A^{\mathsf T}
\right)
\geq
\Tr\left[
\left(
A\mathcal{J}_\text{Q} A^{\mathsf T}
\right)^{-1}
\right],
\end{equation}
whenever the target functions are locally identifiable.  Using the
arithmetic--harmonic mean inequality,
\begin{equation}
\Tr\left[
\left(
A\mathcal{J}_\text{Q} A^{\mathsf T}
\right)^{-1}
\right]
\geq
\frac{L^2}
{\Tr(A\mathcal{J}_\text{Q} A^{\mathsf T})}.
\end{equation}
Moreover, $A^{\mathsf T}A$ is an orthogonal projector and therefore
\begin{equation}
\Tr(A\mathcal{J}_\text{Q}A^{\mathsf T})
=
\Tr(\mathcal{J}_\text{Q} A^{\mathsf T}A)
\leq
\Tr \mathcal{J}_\text{Q}
\leq
4NT^2.
\end{equation}
It follows that
\begin{equation}
C_f^\star(I_L)
\geq
\frac{L^2}{4NT^2}
=
\frac{1}{4T^2}.
\label{eq:hadamard-global-lower-bound}
\end{equation}
The state~\eqref{eq:hadamard-optimal-state} saturates this bound.  

\paragraph{Comparison with local parameter estimation.}

Suppose that every $\theta_i$ is instead estimated independently and the
functions are reconstructed classically.  The optimal local variance is
\begin{equation}
\Var(\hat\theta_i)
=
\frac{1}{4T^2}.
\end{equation}
Since every coefficient vector $\alpha_\mu$ is normalized,
\begin{equation}
\sum_i\alpha_{\mu i}^2=1,
\end{equation}
we obtain
\begin{equation}
\Var(\hat f_\mu)
=
\frac{1}{4T^2}.
\end{equation}
Summing over the $L$ functions therefore gives
\begin{equation}
C_{\mathrm{local}}
=
\frac{L}{4T^2}\;,
\end{equation}
i.e. a factor $\sqrt{N}$ worse.



\paragraph{Comparison with optimized sequential estimation.}

We next compare with the optimized sequential strategy of
Ref.~\cite{bringewatt2021protocols}, which allows one to replace the desired functions
by any invertible linear combination of them, estimate those transformed
functions one at a time, and reconstruct the original target functions.

Let
\begin{equation}
g_k
=
x_k^{\mathsf T}\boldsymbol f,
\end{equation}
where the row vectors $x_k^{\mathsf T}$ form an invertible
$L\times L$ matrix $X$.  The coefficient vector of $g_k$ in the original
Hamiltonian-parameter space is
\begin{equation}
b_k
=
A^{\mathsf T}x_k.
\end{equation}
Since $AA^{\mathsf T}=I_L$,
\begin{equation}
|b_k|_2
=
|x_k|_2.
\end{equation}
For any $N$-component vector,
\begin{equation}
|b_k|_\infty^2
\geq
\frac{|b_k|_2^2}{N}
=
\frac{|x_k|_2^2}{N}.
\end{equation}
If an interrogation time $t_k$ is allocated to estimating $g_k$, its
single-function variance therefore obeys
\begin{equation}
\Var(\hat g_k)
\geq
\frac{|x_k|_2^2}
{4Nt_k^2}.
\label{eq:seq-gk-bound}
\end{equation}

Let $y_k:=(X^{-1})_{:k}$ denote the $k$th column of $X^{-1}$.  Since
$\boldsymbol f=X^{-1}\boldsymbol g$, the contribution of the estimate
$\hat g_k$ to the total weighted variance is
\begin{equation}
|y_k|_2^2\Var(\hat g_k).
\end{equation}
Moreover, $x_k^{\mathsf T}y_k=1$ and so by Cauchy--Schwarz
\begin{equation}
|x_k|_2^2|y_k|_2^2
\geq1.
\end{equation}
Consequently,
\begin{equation}
C_{\mathrm{seq}}
\geq
\frac1{4N}
\sum_{k=1}^{L}\frac1{t_k^2}.
\end{equation}
Subject to
\begin{equation}
\sum_{k=1}^{L}t_k=T,
\end{equation}
convexity gives
\begin{equation}
\sum_{k=1}^{L}\frac1{t_k^2}
\geq
\frac{L^3}{T^2}.
\end{equation}
Thus
\begin{equation}
C_{\mathrm{seq}}
\geq
\frac{L^3}{4NT^2}
=
\frac{L}{4T^2}.
\label{eq:hadamard-sequential-bound}
\end{equation}
This value is attained by taking $X=I_L$ and assigning equal time
$t_k=T/L$ to each of the original Hadamard functions.  Hence the optimal simultaneous estimation protocol achieves a $\sqrt{N}$ advantage over the optimal sequential protocol.

\paragraph{Comparison with the signed-sensor-symmetric ansatz.}

The signed-sensor-symmetric family considered in
Ref.~\cite{bringewatt2021protocols} has a QFI matrix of the form
\begin{equation}
\QFI
=
4T^2
\left[
(1-\eta)I_N
+
\eta\omega\omega^{\mathsf T}
\right],
\label{eq:ss-QFI}
\end{equation}
where $\omega_i=\pm1$ and positivity requires
\begin{equation}
-\frac{1}{N-1}
\leq
\eta
\leq1.
\end{equation}
This matrix has one distinguished collective direction proportional to
$\omega$, while all $N-1$ orthogonal directions have the same eigenvalue.

Let $P=A^{\mathsf T}A$ be the projector onto the $L$-dimensional target
subspace, and define
\begin{equation}
q
:=
\left|
P\frac{\omega}{\sqrt N}
\right|^2,
\qquad
0\leq q\leq1.
\end{equation}
The function-estimation cost associated with
Eq.~\eqref{eq:ss-QFI} is
\begin{equation}
C_{\mathrm{ss}}
=
\frac1{4T^2}
\left[
\frac{L-q}{1-\eta}
+
\frac{q}{1+(N-1)\eta}
\right].
\label{eq:ss-cost}
\end{equation}
For $\eta\geq0$,
\begin{equation}
C_{\mathrm{ss}}
\geq
\frac{L-1}{4T^2}.
\end{equation}
For $\eta<0$, positivity implies
\begin{equation}
\frac1{1-\eta}
\geq
\frac{N-1}{N},
\end{equation}
and hence
\begin{equation}
C_{\mathrm{ss}}
\geq
\frac{(L-1)(N-1)}
{4NT^2}.
\end{equation}
Therefore, in either case,
\begin{equation}
C_{\mathrm{ss}}
=
\Omega\left(\frac{L}{T^2}\right)\;.
\end{equation}
Hence the attainable optimum is a factor $\sqrt N$ below the optimized time-divided scalar protocol~\cite{bringewatt2021protocols}, in which each repetition
allocates its interrogation time $T$ among the target functions. This comparison concerns time allocation within each repetition. For this problem, allocating equal numbers of full-duration
repetitions to the individual functions also attains the joint optimum: when $\nu$ is divisible by $L$, this gives total cost
$L^2/(4N\nu T^2)$. Thus, coherence between the function branches is not necessary to attain the optimum.

Optimal multifunction estimation therefore exhibits a $\Theta(\sqrt N)$ advantage over independent local-parameter estimation, optimized time-divided scalar estimation, and the signed-sensor-symmetric
probe family.

\subsection{Collective displacement estimation in a
bosonic sensor network}
\label{sec:gaussian-displacement-example}

Our final example considers multifunction estimation with Gaussian systems. In this example, we constrain the total input mean photon number of the sensing modes to $E$ and allow noiseless ancilla modes. We also restrict to controls that do not add energy to the system, ensuring the energy of the sensing state remains constant throughout the protocol. Bosonic dark-matter fields can induce coherent
displacements in a network of cavity
sensors~\cite{Brady2022EntangledSensors}. Motivated by
this setting, consider the ideal lossless effective
Hamiltonian
\begin{equation}
 H=\sum_{j=1}^n(x_jp_j-y_jq_j),\qquad
 [q_j,p_k]=i\delta_{jk},
 \label{eq:dm-displacement-H}
\end{equation}
in a rotating frame at a chosen trial frequency. The real
parameters $x_j,y_j$ include the known transduction factors
and are held fixed within the interrogation interval. We wish to estimate the two functions
\begin{equation}
 f_x=\frac1n\sum_{j=1}^n x_j,\qquad
 f_y=\frac1n\sum_{j=1}^n y_j.
 \label{eq:dm-targets}
\end{equation}
The local displacements need not be identical. As shown in
Appendix~\ref{app:gaussian-functions}, the optimal single-copy locally unbiased cost is
\begin{equation}
 \min\{\operatorname{Var}(\hat f_x)
      +\operatorname{Var}(\hat f_y)\}
 =\frac{2(\sqrt{E+1}-\sqrt E)^2}{nT^2}.
 \label{eq:dm-optimal-cost}
\end{equation}
This optimum holds over arbitrary input probes and final
measurements under the stated resource constraint, and is
attained by a pure Gaussian probe.

To construct an attaining protocol, define
$a_j=(q_j+ip_j)/\sqrt2$ and the collective sensing mode
$b=n^{-1/2}\sum_j a_j$. Prepare $b$ and a retained idler
$c$ in a two-mode squeezed vacuum with squeezing $s\ge0$,
choosing its phase so that $q_b-q_c$ and $p_b+p_c$ are
squeezed. Leave the orthogonal sensing modes in vacuum.
A passive network distributes $b$ among the sensing sites
before the interrogation and recombines them afterward.
The sensing mean photon number is $E=\sinh^2s$; the idler contains
a further $E$ excitations, so the total mean photon number of this construction is $2E$.

After evolution for time $T$, jointly measure the commuting
observables
\begin{equation}
 Q=q_b-q_c,\qquad P=p_b+p_c,\qquad [Q,P]=0.
\end{equation}
They can be measured using a balanced beam splitter and
orthogonal homodyne
measurements~\cite{Bradshaw2018JointQuadratures}. Their
statistics satisfy
\begin{align}
 \langle Q\rangle&=T\sqrt n\,f_x,&
 \langle P\rangle&=T\sqrt n\,f_y,\\
 \operatorname{Var}(Q)&=e^{-2s},&
 \operatorname{Var}(P)&=e^{-2s},\qquad
 \operatorname{Cov}(Q,P)=0.
\end{align}
Consequently, returning
$\hat f_x=Q/(T\sqrt n)$ and
$\hat f_y=P/(T\sqrt n)$ gives
\begin{equation}
 V_f=\frac{(\sqrt{E+1}-\sqrt{E})^2}{nT^2}I_2,
\end{equation}
which attains Eq.~\eqref{eq:dm-optimal-cost}. No operation
is needed during the sensing interval. These expressions hold exactly for arbitrary values of all local
displacements. The measurement and estimators are independent
of the unknown parameters, and the estimators are globally
unbiased with parameter-independent covariance. Thus this example
attains the local optimum at every parameter value in a single
interrogation, without preliminary localization or an asymptotic
number of repetitions.

\paragraph{Comparison with independent sensors.}
We now compare our optimal protocol with two protocols that do not use entanglement across different modes. An experimentally friendly protocol is to use coherent state probes and heterodyne detection which gives a total cost of
$C_{\mathrm{coh}}=2/(nT^2)$. In contrast, our optimal protocol, Eq.~\eqref{eq:dm-optimal-cost}.
improves on this by a factor $(\sqrt{E+1}+\sqrt E)^2$.
A stronger benchmark for comparison is to consider individual two mode squeezed vacuum states in each mode combined with the joint readout of
Ref.~\cite{Bradshaw2018JointQuadratures}. Sharing the total sensing energy equally gives
\begin{equation}
C_{\mathrm{ind}}
=\frac{2}{nT^2}
\left(\sqrt{E/n+1}-\sqrt{E/n}\right)^2.
\end{equation}
Equally shared energy minimises the cost within this independent-sensor
strategy, by convexity of the single-sensor cost in its energy.
The collective protocol has a lower cost for $E>0$ and $n>1$;
$C_{\mathrm{ind}}/C_f^\star(I_2;E)$ approaches $n$ when $E/n\gg1$.
At fixed total $E$, this ratio instead approaches
$(\sqrt{E+1}+\sqrt E)^2$ as $n$ increases.

Before concluding this example, it is worth noting that this idealized estimation problem does not include the stochastic phase averaging, cavity loss, or bandwidth optimization entering a dark-matter scan-rate calculation. Appendix~\ref{app:gaussian-functions} also proves optimality of the corresponding single-quadrature
split-squeezed-vacuum architecture in the lossless,
energy-constrained setting.

\section{Discussion}
\label{sec:discussion}
Despite significant recent interest in estimating functions of Hamiltonian parameters, rather than the parameters themselves~\cite{eldredge2018optimal,oh2020optimal,Qian2021,triggiani2021heisenberg,hamann2022approximate,Ehrenberg2023,Bringewatt2024,abbasgholinejad2025optimally,Bate2025}, the ultimate attainable limit when estimating multiple functions had remained unclear. In this work we have resolved this issue. Notably, under reasonable assumptions about the locality of the model, dynamic control is not required to achieve the ultimate sensitivity. Our optimum is exactly attainable in the single-copy locally estimation setting. This intrinsically assumes knowledge of the operating point and there are known difficulties when extending to global estimation~\cite{Gorecki2020Pi}. In spite of these difficulties, for the $N$-sensor example in Sec.\ \ref{sec:three-sensor-example}, Appendix \ref{apen:nonasymptEx1} provides an explicit
finite-resource protocol for global estimation achieving the local optimum within a
constant factor in mean-square error. Here we have only considered ideal evolution, such that Heisenberg scaling in $T$ is always achievable. This work is concerned with the prefactor of the $T$-dependent term, which, as the example in Section~\ref{sec:hadamard-example} shows, can be a scalable advantage. However, recent work has considered the limits of function estimation in the presence of noise~\cite{abbasgholinejad2026error}. In the future it would be beneficial to extend our work to this setting.



\section*{Acknowledgements}
L.O.C.~was supported in part by the National Science Foundation under Award No. 2533041. L.O.C., E.A., Z.Y.W, and A.V.G.~were supported in part by ONR MURI, AFOSR MURI, NSF RQS (award No.~2120757),  NSF STAQ program, DoE ASCR Quantum Testbed Pathfinder program (award No.~DE-SC0024220),  ARL (W911NF-24-2-0107), and NQVL:QSTD:Design:FTL. L.O.C., E.A., Z.Y.W, and A.V.G.~also acknowledge support from the U.S.~Department of Energy, Office of Science, National Quantum Information Science Research Centers, Quantum Systems Accelerator (award No.~DE-SCL0000121) and from the U.S.~Department of Energy, Office of Science, Accelerated Research in Quantum Computing, Fundamental Algorithmic Research toward Quantum Utility (FAR-Qu). J.B. notes that the views expressed in this work are those of the author and do not reflect the official policy of the United States Naval Academy or any department of the United States government.

\appendix
\newpage
\widetext

\section{Local estimation}
\label{apen:global}
The results in the main text, namely the bounds in Proposition~\ref{prop:exact-pure-output-SDP}, and Theorems \ref{prop:exact-function-SDP}, and \ref{prop:controlfree2} intrinsically assume that $\boldsymbol\theta$ is known in advance. We stress that these results do not require the true values $\boldsymbol\theta$ to be close to zero. Provided they are sufficiently well known, control can be applied such that the effective parameters are close to zero. Below, in Appendix~\ref{apensubsec:repeat} we first demonstrate that with asymptotically large $\nu$ this assumption is justified. Then in Appendix~\ref{apensubsec:nonlinear} we consider how more general non-linear functions can be linearised using a negligible fraction of the total time. Note also that in Appendix~\ref{apen:nonasymptEx1}, we present a non-asymptotic protocol that doesn't rely on local estimation assumptions for the example in Section~\ref{sec:three-sensor-example}.

\subsection{Repeated-copy adaptive protocol}
\label{apensubsec:repeat}
Fix an interrogation time $T_{0}$ per copy. Use
$\nu_{1}=\nu^{\alpha}$ copies, with $1/2<\alpha<1$, for a preliminary measurement and obtain a consistent estimate
$\tilde{\boldsymbol\theta}$. On the remaining
$\nu_{2}=\nu-\nu_{1}$ copies, implement the probe and measurement optimized at
$\tilde{\boldsymbol\theta}$. If
$\delta\boldsymbol f(x;\tilde{\boldsymbol\theta})$ denotes the corresponding
local outcome offset, return the estimate
\begin{equation}
    \hat{\boldsymbol f}
    =f(\tilde{\boldsymbol\theta})
     +\frac{1}{\nu_{2}}
      \sum_{k=1}^{\nu_{2}}
      \delta\boldsymbol f
      (x_{k};\tilde{\boldsymbol\theta}).
    \label{eq:adaptive-one-step-estimator}
\end{equation}
Under the usual smoothness and nonsingularity assumptions, the first stage uses
a vanishing fraction of the copies, while the measurement mismatch is
asymptotically negligible.  Equation~\eqref{eq:adaptive-one-step-estimator}
therefore attains the local covariance at the true, possibly large,
$\boldsymbol\theta$.

\subsection{Coherent-time protocol for nonlinear Hamiltonians}
\label{apensubsec:nonlinear}
Throughout this section, we assume the above limit of $\nu\to\infty$ is satisfied. Consider
\begin{equation}
    H_{0}(\boldsymbol\theta)
    =\sum_{j=1}^{m}f_{j}(\boldsymbol\theta)g_{j}
\end{equation}
and a scalar target $q(\boldsymbol\theta)$.  Following
Ref.~\cite{Abbasgholinejad2026}, divide the total interrogation time as
$t=t_{1}+t_{2}$.  In stage 1, use a Hamiltonian-learning procedure to obtain
\begin{equation}
    \|\tilde{\boldsymbol\theta}-\boldsymbol\theta\|
    =O(t_{1}^{-1})\;.
    \label{eq:coarse-Hamiltonian-localization}
\end{equation}
Assuming the known Hamiltonian
$H_{0}(\tilde{\boldsymbol\theta})$ can be synthesized with the opposite sign,
subtract it during stage 2.  Then
\begin{align}
    H_{0}(\boldsymbol\theta)-H_{0}(\tilde{\boldsymbol\theta})
    &=\sum_{i=1}^{p}\delta\theta_{i}
      G_{i}(\tilde{\boldsymbol\theta})+R_{H},
    &\|R_{H}\|&=O(t_{1}^{-2}),
    \label{eq:nonlinear-Hamiltonian-linearization}\\
    q(\boldsymbol\theta)
    &=q(\tilde{\boldsymbol\theta})
      +\nabla q(\tilde{\boldsymbol\theta})^{\mathsf T}
       \delta\boldsymbol\theta+R_{q},
    &|R_{q}|&=O(t_{1}^{-2}),
    \label{eq:nonlinear-function-linearization}
\end{align}
where
$\delta\boldsymbol\theta=\boldsymbol\theta-
\tilde{\boldsymbol\theta}$.  

At this operating point, we then proceed with the optimal linear protocol.  The Taylor remainders are negligible relative to the $t_{2}^{-2}$ variance when
\begin{equation}
    \frac{t_{1}}{t_{2}}\longrightarrow0,
    \qquad
    \frac{t_{2}}{t_{1}^{2}}\longrightarrow0.
    \label{eq:two-stage-time-conditions}
\end{equation}
For instance, $t_{2}\asymp t$ and
$t_{1}\asymp t^{\alpha}$ with $1/2<\alpha<1$ satisfy these conditions
\cite{Abbasgholinejad2026}.  This removes the need to assume that the true
Hamiltonian coefficients are intrinsically small; only the residual model used
in the final stage is linearized.

\section{Overlap with nuisance parameter estimation}
\label{subsubsec:nuisance}
Using Hamiltonian controls, Ref.~\cite{Abbasgholinejad2026} has recently provided an optimal protocol for estimating a single function. It is however, interesting to note that we can derive an optimal protocol through the lens of nuisance parameter estimation. In this appendix we elaborate on this.

For a scalar function $q(\boldsymbol\theta)$, Suzuki, Yang, and Hayashi proved
that the SLD function bound is exactly attainable in the locally unbiased
one-copy problem, even in the presence of nuisance parameters
\cite{suzuki2020quantum}.  Let
\begin{equation}
    a:=\nabla q(\boldsymbol\theta_{0}),
    \qquad
    v:=\QFI^{-1}a.
\end{equation}
Then
\begin{equation}
    \operatorname{Var}(\hat q)
    \geq a^{\mathsf T}\QFI^{-1}a,
    \label{eq:Suzuki-function-bound}
\end{equation}
and the bound is attained by measuring the spectral POVM of the effective SLD
\begin{equation}
    L_{q}^{\mathrm{eff}}
    :=\sum_{i=1}^{p}v_{i}L_{i}^{\mathrm S}.
    \label{eq:effective-function-SLD}
\end{equation}
If
$L_{q}^{\mathrm{eff}}=\sum_{x}\lambda_{x}\Pi_{x}$, return
\begin{equation}
    \hat q(x)=q(\boldsymbol\theta_{0})+\lambda_{x}.
    \label{eq:Suzuki-estimator}
\end{equation}
Indeed,
\begin{align}
    \mathbb E_{\boldsymbol\theta_{0}}[L_{q}^{\mathrm{eff}}]&=0,\\
    \left.\partial_{i}\mathbb E_{\boldsymbol\theta}
    [L_{q}^{\mathrm{eff}}]\right|_{\boldsymbol\theta_{0}}
    &=\frac12\text{Tr}\!\left[\rho
      \{L_{i}^{\mathrm S},L_{q}^{\mathrm{eff}}\}\right]
      =(\QFI v)_{i}=a_{i},\\
    \text{Tr}\!\left[\rho(L_{q}^{\mathrm{eff}})^{2}\right]
    &=v^{\mathsf T}\QFI v=a^{\mathsf T}\QFI^{-1}a.
\end{align}
For $\nu$ independent repetitions, averaging the outcome offsets divides the
variance by $\nu$.

For a pure model, the POVM has a simple two-dimensional form.  Define
\begin{equation}
    \ket{u}:=\sum_{i=1}^{p}v_{i}\ket{\ell_{i}},
    \qquad
    \langle u|u\rangle=a^{\mathsf T}\QFI^{-1}a.
\end{equation}
On the span of $\ket{\Psi_{\rho}}$ and $\ket{u}$,
\begin{equation}
    L_{q}^{\mathrm{eff}}
    =\ket{u}\!\bra{\Psi_{\rho}}
     +\ket{\Psi_{\rho}}\!\bra{u}.
\end{equation}
Its nonzero eigenvectors are
\begin{equation}
    \ket{m_{\pm}}
    =\frac{1}{\sqrt2}
      \left(\ket{\Psi_{\rho}}\pm\frac{\ket{u}}{\|u\|}\right),
    \qquad
    \lambda_{\pm}=\pm\|u\|.
    \label{eq:explicit-Suzuki-PVM}
\end{equation}
Measuring
$\{\ket{m_{+}}\!\bra{m_{+}},
\ket{m_{-}}\!\bra{m_{-}},I-\Pi_{+}-\Pi_{-}\}$ and assigning
$q(\boldsymbol\theta_{0})\pm\|u\|$ to the two nonzero-probability outcomes
attains Eq.~\eqref{eq:Suzuki-function-bound}.

\section{The multiparameter spectral-range bound is not generally attainable}
\label{subsec:Boixo-joint-attainability}
In this appendix, we discuss the naive extension of the single parameter bound given in Eq.~\eqref{eq:single-parameter-CRB} to multiple parameters, and why this does not necessarily give a tight bound. Eq.~\eqref{eq:single-parameter-CRB} gives the ultimate limit with which any single parameter can be estimated. When estimating multiple parameters, with the same input state it may not be possible to simultaneously attain this bound for every parameter. This is probe state incompatibility. Furthermore, even if probe state incompatibility is not an issue, measurement incompatibility, i.e. inequality in Eq.~\eqref{eq:QCRB}, may still prevent the above bound being simultaneously achieved. Applying Ref.\cite{boixo2007generalized} to the
$i$th parameter, we find
\begin{equation}
    \mathcal J_{\text{Q},ii}=4\operatorname{Var}_{\rho}(K_{i})
    \leq \|K_{i}\|_{\mathrm s}^{2}
    \leq T^{2}\|G_{i}\|_{\mathrm s}^{2}
    =:b_{i}^{2}\;.
    \label{eq:Boixo-diagonal-bound}
\end{equation}
The final inequality follows from
$K_{i}=\int_{0}^{T}U(s)^{\dagger}G_{i}U(s)\,\mathrm ds$, unitary invariance,
and the triangle inequality for the spectral range.

Applying the one-parameter inequality separately to each coordinate gives the following:
\begin{equation}
    (V_{\boldsymbol\theta})_{ii}
    \geq\frac{1}{\nu}(\mathcal J_{\text{Q}}^{-1})_{ii}
    \geq\frac{1}{\nu \mathcal J_{\text{Q},ii}}
    \geq\frac{1}{\nu b_{i}^{2}}.
    \label{eq:componentwise-Boixo-chain}
\end{equation}
The last expressions are not, in general, jointly attainable.  Three independent
obstructions can occur: one probe may fail to maximize all generator variances;
real covariances may make $\QFI$ nondiagonal, so that
$(\QFI^{-1})_{ii}>1/\mathcal{J}_{\text{Q},ii}$; and even a maximal diagonal QFIM may be incompatible
with a common measurement. The following theorem restates the
unitary-model compatibility criterion of Ragy \emph{et al.}~\cite{ragy2016compatibility} (Sec.~V, in particular Eq.~(22)), together with Matsumoto's pure-state
attainability condition~
\cite{matsumoto2002}, in terms of the effective
generators $K_i$ and their spectral-range bounds. We include the proof for
completeness.

\begin{theorem}
\label{thm:simultaneous-Boixo}
Consider the simultaneous estimation of all $p$ parameters in a Hamiltonian of the form in Eq.~\eqref{eq:null-point-linearization}. Then the covariance
\begin{equation}
    V_{\mathrm B}
    =\frac{1}{\nu}\diag(b_{1}^{-2},\ldots,b_{p}^{-2})
    \label{eq:target-Boixo-covariance}
\end{equation}
is attainable if and only if there exist a single probe state and controls such that
\begin{align}
    4\operatorname{Var}_{\rho}(K_{i})&=b_{i}^{2},
    &&i=1,\ldots,p,
    \label{eq:Boixo-maximal-variance}\\
    \text{Tr}\!\left(\rho\,\Delta K_{i}\Delta K_{j}\right)&=0,
    &&i\neq j,
    \label{eq:Boixo-complex-orthogonality}
\end{align}
where
$\Delta K_{i}=K_{i}-\text{Tr}(\rho K_{i})I$. 
\end{theorem}

\begin{proof}
If Eq.~\eqref{eq:target-Boixo-covariance} is attained, equality must hold in
every step of Eq.~\eqref{eq:componentwise-Boixo-chain}.  For a positive
definite matrix $J$,
$(J^{-1})_{ii}\geq1/J_{ii}$, with equality if and only if the $i$th row and
column have no off-diagonal entries.  Equality for every coordinate therefore
forces
$\QFI=\diag(b_{1}^{2},\ldots,b_{p}^{2})$.  Moreover,
$V_{\mathrm B}-\QFI^{-1}/\nu\succeq0$ has zero diagonal and hence vanishes.

Since the SLD bound is attained, Matsumoto's theorem~\cite{matsumoto2002}
also implies
$\operatorname{Im}\operatorname{Tr}(\rho\,\Delta K_i\Delta K_j)=0$.
Together with the diagonal QFI, this establishes
Eq.~\eqref{eq:Boixo-complex-orthogonality}.
Conversely, Eqs.~\eqref{eq:Boixo-maximal-variance}
and~\eqref{eq:Boixo-complex-orthogonality} give
$\QFI=\diag(b_1^2,\ldots,b_p^2)$ and a real tangent Gram matrix.
Matsumoto's theorem therefore guarantees an attaining measurement;
averaging $\nu$ independent repetitions yields $V_{\mathrm B}$.
\end{proof}

\section{Proof that control is not necessary for optimal multiparameter Hamiltonian estimation in the local setting}
\label{apen:prooftheoremnocontrol}
We now present a proof of both Proposition.~\ref{prop:controlfree} and Theorem~\ref{prop:controlfree2}.

\begin{proof}
It is enough first to treat a coherent controlled protocol.  Intermediate
measurements, classical feed-forward, and resets can be included by coherently
storing their outcomes in additional noiseless registers and deferring the
measurement to the end. Let $V(s)$ denote the propagator generated by the known, parameter-independent
controls at the null operating point $\boldsymbol\theta_0$, acting on the joint
system--ancilla space $S\otimes A$, with $V(0)=I$.  We assume that $H_0(\boldsymbol\theta_0)=0$ up to an irrelevant multiple of the identity (Eq.~\eqref{eq:null-point-condition}).  Close to the operating point we
may therefore write
\begin{equation}
H_0(\boldsymbol\theta_0+\delta\boldsymbol\theta)
=
\sum_j \delta\theta_j G_j
+O(|\delta\boldsymbol\theta|^2),
\end{equation}
where
\begin{equation}
G_j
=
\left.
\frac{\partial H_0(\boldsymbol\theta)}
{\partial\theta_j}
\right|_{\boldsymbol\theta_0}.
\end{equation}
This is simply Eq.~\eqref{eq:null-point-linearization} in the main text. It is convenient to move to the interaction picture defined by the known
control evolution $V(s)$.  The full propagator may be written as
\begin{equation}
U_{\boldsymbol\theta}(T)
=
V(T)U_I(\boldsymbol\theta,T),
\end{equation}
where the interaction-picture Hamiltonian is
\begin{equation}
H_I(s,\boldsymbol\theta)
=
V(s)^\dagger
\bigl(H_0(\boldsymbol\theta)\otimes I_A\bigr)
V(s).
\end{equation}
Since $H_0(\boldsymbol\theta_0)=0$, one has exactly
\begin{equation}
U_I(\boldsymbol\theta_0,T)=I.
\end{equation}
The known final unitary $V(T)$ contains no information about
$\boldsymbol\theta$ and can therefore be absorbed into the final POVM.  Thus
all of the local parameter dependence is contained in $U_I$.

Expanding the interaction-picture propagator to first order in
$\delta\boldsymbol\theta$ gives
\begin{align}
\begin{split}
    U_I(\boldsymbol\theta_0+\delta\boldsymbol\theta,T)
&=
I
-i\int_0^T
H_I(s,\boldsymbol\theta_0+\delta\boldsymbol\theta)
\;\mathrm ds
+O(|\delta\boldsymbol\theta|^2)
\\
&=
I
-i\sum_j
\delta\theta_j
\int_0^T
V(s)^\dagger
(G_j\otimes I_A)
V(s)\;\mathrm ds
+O(|\delta\boldsymbol\theta|^2).
\end{split}
\end{align}
Here all time-ordering corrections enter only at second order, since the
interaction-picture Hamiltonian itself is already first order in
$\delta\boldsymbol\theta$.  We therefore identify the controlled local
generators associated with each parameter
\begin{equation}
K_j^{\mathrm c}
=
\int_0^T
V(s)^\dagger(G_j\otimes I_A)V(s)\;\mathrm ds.
\label{eq:controlled-local-generator-null}
\end{equation}
Equivalently,
\begin{equation}
\left.
\partial_j U_I(\boldsymbol\theta,T)
\right|_{\boldsymbol\theta_0}
=
-iK_j^{\mathrm c}.
\end{equation}

Let
\begin{equation}
\mathcal U_{\boldsymbol\theta}^{\mathrm c}(X)
=
U_I(\boldsymbol\theta,T)
X
U_I(\boldsymbol\theta,T)^\dagger
\end{equation}
denote the corresponding interaction-picture channel.  Differentiating with
respect to $\theta_j$ gives
\begin{align}
\partial_j
\mathcal U_{\boldsymbol\theta}^{\mathrm c}(X)
&=
(\partial_j U_I)XU_I^\dagger
+
U_IX(\partial_jU_I^\dagger).
\end{align}
At $\boldsymbol\theta=\boldsymbol\theta_0$ we have $U_I=I$,
$\partial_jU_I=-iK_j^{\mathrm c}$, and
$\partial_jU_I^\dagger=iK_j^{\mathrm c}$.  Hence
\begin{equation}
\left.
\partial_j\mathcal U_{\boldsymbol\theta}^{\mathrm c}(X)
\right|_{\boldsymbol\theta_0}
=
-i[K_j^{\mathrm c},X].
\label{eq:controlled-channel-derivative}
\end{equation}

We now construct a protocol with no control operations during the sensing
interval that reproduces exactly the same first-order channel model.  Choose a
time $s\in[0,T]$ uniformly at random.  Before the sensing interval apply the
known unitary $V(s)$, then allow the unknown Hamiltonian to act freely for the
full interrogation time $T$, and finally apply $V(s)^\dagger$.  As before, the
final unitary may be absorbed into the POVM.  For a fixed value of $s$, the
resulting unitary is
\begin{equation}
W_s(\boldsymbol\theta)
:=
V(s)^\dagger
e^{-iT[H_0(\boldsymbol\theta)\otimes I_A]}
V(s).
\end{equation}
Averaging over $s$ gives the randomized control-free channel
\begin{equation}
\mathcal F_{\boldsymbol\theta}(X)
:=
\frac1T\int_0^T
W_s(\boldsymbol\theta)
X
W_s(\boldsymbol\theta)^\dagger
\;\mathrm ds.
\label{eq:randomized-control-free-channel}
\end{equation}
No operation occurs during the free evolution itself.

At the null point,
\begin{equation}
W_s(\boldsymbol\theta_0)=I
\end{equation}
for every $s$, and hence
\begin{equation}
\mathcal F_{\boldsymbol\theta_0}
=I
\end{equation}
To calculate the derivative, note that $V(s)$ is independent of the unknown
parameters, so
\begin{equation}
\left.
\partial_j W_s(\boldsymbol\theta)
\right|_{\boldsymbol\theta_0}
=
V(s)^\dagger
\left.
\partial_j
e^{-iT[H_0(\boldsymbol\theta)\otimes I_A]}
\right|_{\boldsymbol\theta_0}
V(s).
\end{equation}
Since the Hamiltonian vanishes at the operating point,
\begin{equation}
\left.
\partial_j
e^{-iT[H_0(\boldsymbol\theta)\otimes I_A]}
\right|_{\boldsymbol\theta_0}
=
-iT(G_j\otimes I_A),
\end{equation}
and therefore
\begin{equation}
\left.
\partial_j W_s(\boldsymbol\theta)
\right|_{\boldsymbol\theta_0}
=
-iT
V(s)^\dagger(G_j\otimes I_A)V(s).
\end{equation}

For the channel associated with a fixed $s$,
\begin{equation}
\mathcal W_{s,\boldsymbol\theta}(X)
=
W_s(\boldsymbol\theta)
X
W_s(\boldsymbol\theta)^\dagger,
\end{equation}
we consequently obtain
\begin{align}
\left.
\partial_j
\mathcal W_{s,\boldsymbol\theta}(X)
\right|_{\boldsymbol\theta_0}
&=
-iT
\left[
V(s)^\dagger(G_j\otimes I_A)V(s),
X
\right].
\end{align}
Averaging over $s$ then gives
\begin{align}
\begin{split}
    \left.
\partial_j\mathcal F_{\boldsymbol\theta}(X)
\right|_{\boldsymbol\theta_0}
&=
-\frac{i}{T}\int_0^T
\left[
T V(s)^\dagger(G_j\otimes I_A)V(s),
X
\right]
\;\mathrm ds
\\
&=
-i
\left[
\int_0^T
V(s)^\dagger(G_j\otimes I_A)V(s)\;\mathrm ds,
X
\right]
\\
&=
-i[K_j^{\mathrm c},X].
\end{split}
\label{eq:free-channel-derivative}
\end{align}

Equations~\eqref{eq:controlled-channel-derivative} and
\eqref{eq:free-channel-derivative} therefore show that the dynamically
controlled protocol and the randomized control-free protocol have the same
zeroth- and first-order channel behaviour at the operating point:
\begin{equation}
\mathcal F_{\boldsymbol\theta_0}
=
\mathcal U_{\boldsymbol\theta_0}^{\mathrm c},
\qquad
\left.
\partial_j\mathcal F_{\boldsymbol\theta}
\right|_{\boldsymbol\theta_0}
=
\left.
\partial_j\mathcal U_{\boldsymbol\theta}^{\mathrm c}
\right|_{\boldsymbol\theta_0}
\quad\text{for every }j.
\label{eq:first-order-channel-equivalence}
\end{equation}
Thus the two protocols therefore implement the same channel to first order in $\boldsymbol\theta_0$. They may differ at second and higher orders in
$\delta\boldsymbol\theta$, but all locally unbiased estimation problems depend
only on the channel and its first derivatives at the operating point. In
particular, the entire tuple of controlled local generators
$(K_1^{\mathrm c},\ldots,K_p^{\mathrm c})$ is reproduced simultaneously by a
protocol involving only control operations before and after the sensing
interval.

Fix an input state and a POVM $\{M_x\}$.  If $p_x^{\mathrm c}$ and
$p_x^{\mathrm f}$ denote the controlled and control-free outcome
probabilities, Eq.~\eqref{eq:first-order-channel-equivalence} implies
\begin{equation}
    p_x^{\mathrm f}(\boldsymbol\theta_0)
    =p_x^{\mathrm c}(\boldsymbol\theta_0),
    \qquad
    \left.\partial_jp_x^{\mathrm f}\right|_{\boldsymbol\theta_0}
    =\left.\partial_jp_x^{\mathrm c}\right|_{\boldsymbol\theta_0}
    \quad\text{for all }x,j.
    \label{eq:probability-jet-equivalence}
\end{equation}
For estimator values $\widehat{\boldsymbol f}(x)$, local unbiasedness is
exactly
\begin{align}
    \sum_x\!\left[\widehat f_\mu(x)-f_{0,\mu}\right]
      p_x(\boldsymbol\theta_0)&=0,
      \label{eq:function-local-unbiased-mean}\\
    \sum_x\!\left[\widehat f_\mu(x)-f_{0,\mu}\right]
      \left.\partial_jp_x\right|_{\boldsymbol\theta_0}
      &=A_{\mu j}.
      \label{eq:function-local-unbiased-derivative}
\end{align}
The covariance at the operating point is
\begin{equation}
    V_{\mu\nu}
    =\sum_x
      [\widehat f_\mu(x)-f_{0,\mu}]
      [\widehat f_\nu(x)-f_{0,\nu}]
      p_x(\boldsymbol\theta_0).
    \label{eq:function-local-covariance}
\end{equation}
Thus Eq.~\eqref{eq:probability-jet-equivalence} preserves all local
unbiasedness constraints for all functions simultaneously and preserves the
entire covariance matrix. Therefore, the first-order outcome probabilities of any control-based protocol can be achieved in a control-free manner. The reverse inclusion is immediate because a control-free protocol is the special controlled protocol with no
control. 
\end{proof}
\section{General example that control is not needed}
\label{apen:singlefunnocont}
Section~\ref{subsec:dynamiccont1fun} presents a protocol proving that under locality assumptions control is not needed for general function estimation. Here we present an explicit construction for a commuting $N$ qubit Hamiltonian that extends the results in Section~\ref{sec:controlfunction}. Consider the Hamiltonian 
\begin{equation}
    H=\sum_{i=1}^N\theta_iZ_i\;,
\end{equation}
where again we are interested in $f=\alpha\cdot\theta$. Denote $m=\arg \max_i |\alpha_i|$, such that $a_m=\alpha_m$. We now define a probability distribution that will allow us to write down the optimal state. We choose $z_m=\pm1$ with probability $1/2$ each. For each choice of $z_m$, we draw $R_i$ from the following distribution
\begin{equation}
    \text{Pr}(R_i=\pm1)=\frac{1\pm c_i}{2}
\end{equation}
where
\begin{equation}
    c_i=\frac{\alpha_i}{a_m}\;.
\end{equation}
We then set $z_i=z_mR_i$. This defines a probability distribution $p_z$ with $2^N$ elements. By definition this distribution satisfied
\begin{equation}
    \mathbb{E}[z_i]=0\;,\mathbb{E}[z_iz_m]=c_i\;.
\end{equation}
We claim that the optimal state for estimating $f$ is
\begin{equation}
    \ket{\psi}=\sum_{z\in\{\pm1\}^N}\sqrt{p_z}\ket{z}\;,
\end{equation}
where the state $\ket{z}$ satisfies $Z_i\ket{z}=z_i\ket{z}$. The state evolves to
\begin{equation}
    \sum_{z\in\{\pm1\}^N}\sqrt{p_z}\mathrm{e}^{-iT\sum_{i=1}^N\theta_iz_i}\ket{z}\;.
\end{equation}
We measure in the same basis as above
\begin{equation}
    \ket{m_\pm}=\frac{1}{\sqrt{2}}\left[\ket{\psi}\pm iZ_m\ket{\psi}\right]\;.
\end{equation}
Exactly at $\theta=0$, we have $p_\pm=1/2$. To first order in $\theta$ we can write the evolved state as
\begin{equation}
   \ket{\psi(\theta)}= \sum_{z\in\{\pm1\}^N}\sqrt{p_z}(1-iT\theta.z)\ket{z}+O(\theta^2)\;.
\end{equation}
We work out the probability of measuring in each basis via two separate calculations for simplicity
\begin{equation}
    \begin{split}
     \braket{\psi|\psi(\theta)}&\approx  \sum_{z\in\{\pm1\}^N}\bra{z}\sqrt{p_z}\sum_{z\in\{\pm1\}^N}\sqrt{p_z}(1-iT\theta.z)\ket{z}\\&=
         1-\sum_{z\in\{\pm1\}^N}\bra{z}\sqrt{p_z}\sum_{z\in\{\pm1\}^N}\sqrt{p_z}(iT\theta.z)\ket{z}\\
        &=1
    \end{split}
\end{equation}
using the fact that $\mathbb{E}[z]=0$ over $p_z$. We also have
\begin{equation}
    \begin{split}
         \braket{\psi|Z_m\psi(\theta)}&\approx \sum_{z\in\{\pm1\}^N}\bra{z}\sqrt{p_z}z_m\sum_{z\in\{\pm1\}^N}\sqrt{p_z}(1-iT\theta.z)\ket{z}\\&=
       \mathbb{E}[z_m]-\sum_{z\in\{\pm1\}^N}\bra{z}\sqrt{p_z}z_m\sum_{z\in\{\pm1\}^N}\sqrt{p_z}(iT\theta.z)\ket{z}\\
        &=-iT\mathbb{E}[z_m\theta.z]=-iT\sum_i\theta_i\mathbb{E}[z_mz_i]=-iT\sum_i\theta_i\frac{\alpha_i}{a_m}=\frac{-iTf}{a_m}\;.
    \end{split}
\end{equation}
Each probability is then given by
\begin{equation}
    |\braket{m_\pm|\psi(\theta)}|^2\approx\frac12\left|1\mp\frac{Tf}{a_m}\right|^2\approx\frac12\mp\frac{Tf}{a_m}\;.
\end{equation}
This gives the desired error.

As a simple example, consider estimating the average of $N$ phase shifts. Then $c_i=1$ and so the only terms that have non-zero probability in $p_z$ are $\ket{0}^{\otimes N}$ and $\ket{1}^{\otimes N}$.

\section{Proof of Theorem~\ref{prop:exact-function-SDP}}
\label{apen:proofmultifun}
In this appendix we present the proof of our main result, Theorem~\ref{prop:exact-function-SDP}, an exact SDP that bounds the attainable precision in multifunction estimation.

\begin{proof}
The result follows directly from the ordinary parameter-estimation SDP by
replacing the local-unbiasedness condition for the parameters by that for the
target functions.

For a fixed probe $\ket{\Psi_\rho}$, let

\begin{equation}
D=(\ket{d_1},\ldots,\ket{d_p}),
\qquad
\ket{d_i}=-2i(K_i\otimes I_R)\ket{\Psi_\rho},
\end{equation}
denote the $p$ tangent vectors of the original Hamiltonian model.  In ordinary
parameter estimation one introduces $p$ estimation vectors
\begin{equation}
X=(\ket{x_1},\ldots,\ket{x_p}),
\end{equation}
which satisfy
\begin{equation}
X^\dagger\ket{\Psi_\rho}=0,
\qquad
\operatorname{Re}(X^\dagger D)=I_p,
\qquad
\operatorname{Im}(X^\dagger X)=0.
\end{equation}

The corresponding Gram-matrix lifting gives the ordinary parameter-estimation
SDP. Now suppose instead that the quantities of interest are
\begin{equation}
\boldsymbol f(\boldsymbol\theta)
=
(f_1(\boldsymbol\theta),\ldots,f_r(\boldsymbol\theta))^{\mathsf T},
\end{equation}
and define their Jacobian at the operating point by
\begin{equation}
A_{\mu i}
=
\left.
\frac{\partial f_\mu}{\partial\theta_i}
\right|_{\boldsymbol\theta_0}.
\end{equation}
Only $r$ estimation vectors are now required,
\begin{equation}
X=(\ket{x_1},\ldots,\ket{x_r}).
\end{equation}
Local unbiasedness for the functions requires
\begin{equation}
\mathbb E_{\boldsymbol\theta_0}[\hat f_\mu]
=
f_\mu(\boldsymbol\theta_0)
\end{equation}
and
\begin{equation}
\left.
\frac{\partial}{\partial\theta_i}
\mathbb E_{\boldsymbol\theta}[\hat f_\mu]
\right|_{\boldsymbol\theta_0}
=
A_{\mu i}.
\end{equation}

In estimation-vector notation these conditions are 
\begin{equation}
X^\dagger\ket{\Psi_\rho}=0,
\qquad
\operatorname{Re}(X^\dagger D)=A.
\end{equation}
Matsumoto's measurement-realizability condition is unchanged,
\begin{equation}
\operatorname{Im}(X^\dagger X)=0.
\end{equation}
Hence there exist real matrices
\begin{equation}
C\in\mathbb R^{r\times p},
\qquad
V=V^{\mathsf T}\in\mathbb R^{r\times r},
\end{equation}
such that
\begin{equation}
X^\dagger D=A+iC,
\qquad
X^\dagger X=V.
\end{equation}
Together with
\begin{equation}
\langle\Psi_\rho|d_i\rangle=-2i\,m_i(\rho),
\qquad
\langle d_i|d_j\rangle=4M_{ij}(\rho),
\end{equation}
the Gram matrix of
\begin{equation}
\ket{\Psi_\rho},
\quad
\ket{d_1},\ldots,\ket{d_p},
\quad
\ket{x_1},\ldots,\ket{x_r}
\end{equation}
is therefore
\begin{equation}
\Gamma_f(\rho,V,C)
=
\begin{pmatrix}
1 & -2i\,m(\rho)^{\mathsf T} & 0\\
2i\,m(\rho) & 4M(\rho) & A^{\mathsf T}-iC^{\mathsf T}\\
0 & A+iC & V
\end{pmatrix}.
\end{equation}

Existence of the estimation vectors is equivalent to
\begin{equation}
\Gamma_f(\rho,V,C)\succeq0.
\end{equation}
Since $V=X^\dagger X$ is the covariance matrix of the function estimator, the
weighted cost is
\begin{equation}
\operatorname{Tr}(WV).
\end{equation}
Finally, optimization over arbitrary pure system--ancilla probes is
equivalent to optimization over their reduced sensor states
\begin{equation}
\rho\succeq0,
\qquad
\operatorname{Tr}\rho=1,
\end{equation}
because all entries of the tangent Gram matrix depend on the purification only
through
\begin{equation}
m_i(\rho)=\operatorname{Tr}(\rho K_i),
\qquad
M_{ij}(\rho)=\operatorname{Tr}(\rho K_iK_j).
\end{equation}
This gives
\begin{equation}
\begin{aligned}
    C_f^\star(W)
    ={}&\min_{\rho,V,C}\operatorname{Tr}(WV)\\
    \mathrm{subject\ to}\quad
    &\rho\succeq0,\qquad \operatorname{Tr}\rho=1,\\
    &V=V^{\mathsf T}\in\mathbb R^{r\times r},
    \qquad C\in\mathbb R^{r\times p},\\
    &
    \begin{pmatrix}
        1 & -2i\,m(\rho)^{\mathsf T} & 0\\
        2i\,m(\rho) & 4M(\rho) & A^{\mathsf T}-iC^{\mathsf T}\\
        0 & A+iC & V
    \end{pmatrix}\succeq0.
\end{aligned}
\end{equation}

For $r=p$ and $A=I_p$, this reduces immediately to the ordinary
parameter-estimation SDP.
\end{proof}


\section{Gaussian models and energy-constrained probe optimization}
\label{app:gaussian-functions}
In this appendix we extend the multifunction estimation results from the main text to Gaussian systems. In Appendix~\ref{apen:gaussHCRB}, we restate the results of Ref.~\cite{ChangGenoniAlbarelli2026}, the HCRB for Gaussian systems. In Appendix~\ref{apen:Gaussfun} we then extend this to function estimation. Finally, in Appendix~\ref{apen:optimalGauss}, we discuss the optimisation over Gaussian input states.

\subsection{The Gaussian Holevo bound}
\label{apen:gaussHCRB}
For an $m$-mode Gaussian model, let
$R=(q_1,p_1,\ldots,q_m,p_m)^{\mathsf T}$, with
$[R_a,R_b]=i\Omega_{ab}$ and
$\Omega=\bigoplus_{j=1}^m
\left(\begin{smallmatrix}0&1\\-1&0\end{smallmatrix}\right)$.
We use the moments
\begin{equation}
 d=\langle R\rangle,\qquad
 \sigma_{ab}=\langle\{R_a-d_a,R_b-d_b\}\rangle,
\end{equation}
so vacuum has $\sigma=I_{2m}$ and physical covariance
matrices satisfy $\sigma+i\Omega\succeq0$. All moments and
derivatives below are evaluated at the operating point.

Chang \emph{et al.}~\cite{ChangGenoniAlbarelli2026} express
the HCRB using zero-mean Hermitian observables of degree
at most two,
\begin{equation}
 X_\mu=u_\mu^{\mathsf T}(R-d)
 +(R-d)^{\mathsf T}Q_\mu(R-d)
 -\tfrac12\operatorname{Tr}(Q_\mu\sigma),
 \label{eq:gaussian-quadratic-observable}
\end{equation}
where $u_\mu$ is real and $Q_\mu$ is real symmetric. Define
\begin{align}
 \mathcal S&=\frac12\begin{pmatrix}
 \sigma-i\Omega&0\\
 0&(\sigma-i\Omega)\otimes(\sigma-i\Omega)
 \end{pmatrix},
 \label{eq:gaussian-inner-product}\\
 D_i&=\begin{pmatrix}
 \partial_i d\\
 \tfrac12\operatorname{vec}(\partial_i\sigma)
 \end{pmatrix},\qquad
 D=(D_1,\ldots,D_p).
\end{align}
Let $X$ collect the coefficient vectors
$(u_\mu^{\mathsf T},
\operatorname{vec}(Q_\mu)^{\mathsf T})^{\mathsf T}$.
Thus $X$ is real, with symmetric quadratic blocks, and
\begin{equation}
 Z_{\mu\nu}=\operatorname{Tr}(X_\mu\rho X_\nu)
 =(X^{\mathsf T}\mathcal S X)_{\mu\nu}.
\end{equation}
For any factorization $\mathcal S=F^\dagger F$, where
$F$ has $k$ rows, the original parameter-estimation bound is
\begin{equation}
\begin{aligned}
 C_{\mathrm H}(W\mid\rho_\theta)
 ={}&\min_{V,X}\operatorname{Tr}(WV)\\
 \text{subject to }{}&
 V=V^{\mathsf T}\in\mathbb R^{p\times p},\\
 &X^{\mathsf T}D=I_p,\\
 &\begin{pmatrix}
 V&X^{\mathsf T}F^\dagger\\
 FX&I_k
 \end{pmatrix}\succeq0.
\end{aligned}
\label{eq:gaussian-Holevo-original}
\end{equation}
The symmetry conditions on the quadratic blocks of $X$
are linear constraints. A positive semidefinite square root
can be used for $F$; no inverse of $\mathcal S$ is required,
including when it is singular. We consider regular
differentiable models, in particular smooth pure-state
unitary families.

\subsection{Extension to functions}
\label{apen:Gaussfun}
For $r$ targets with Jacobian
$A\in\mathbb R^{r\times p}$, the centered estimation
observables must instead obey
\begin{equation}
 \operatorname{Tr}(X_\mu\partial_i\rho)=A_{\mu i}.
\end{equation}
Consequently, the function HCRB is
\begin{equation}
\begin{aligned}
 C_{\mathrm H,f}(W\mid\rho_\theta)
 ={}&\min_{V,X}\operatorname{Tr}(WV)\\
 \text{subject to }{}&
 V=V^{\mathsf T}\in\mathbb R^{r\times r},\\
 &X^{\mathsf T}D=A,\\
 &\begin{pmatrix}
 V&X^{\mathsf T}F^\dagger\\
 FX&I_k
 \end{pmatrix}\succeq0.
\end{aligned}
\label{eq:gaussian-Holevo-functions}
\end{equation}
Here $X$ has $r$ columns. This extension was also noted in
Ref.~\cite{ChangGenoniAlbarelli2026}. It retains the
derivatives with respect to all $p$ parameters, including
nuisance directions. In particular, local estimability
requires $Av=0$ whenever $Dv=0$.

When the output state is pure, the function version of Matsumoto's bound (Theorem~\ref{prop:exact-function-SDP}) gives single-copy local
attainability. This statement
applies to a pure sensor--ancilla states even when the
reduced sensor state is mixed. It permits arbitrary final
POVMs (the optimal POVM need not be Gaussian). For mixed outputs,
Eq.~\eqref{eq:gaussian-Holevo-functions} remains the HCRB, but it is not necessarily attainable with measurements on individual copies of $\rho$.

\subsection{Optimization over Gaussian probes}
\label{apen:optimalGauss}

Evaluating the HCRB for a fixed Gaussian model and optimizing
its input probe are distinct problems. In bosonic sensing,
an unrestricted probe optimization is generally not a
meaningful finite-resource benchmark. For example arbitrarily large
squeezing can often lead to vanishing error. We therefore impose an explicit energy budget. We use mean photon number for this constraint.

Let $n$ of the $m$ accessible modes be sensing modes, and
let the remainder be noiseless retained ancillas. For
input moments $(d_0,\sigma_0)$, define the sensing mean photon number
\begin{equation}
 \mathcal E_S(d_0,\sigma_0)
 =\frac{\operatorname{Tr}\sigma_{0,S}
 +2\|d_{0,S}\|^2-2n}{4}.
 \label{eq:gaussian-sensing-energy}
\end{equation}
Here the subscript $S$ selects the sensing modes. Below we do not constrain the energy of the ancilla modes.

For a Gaussian unitary encoding, write
\begin{equation}
 d_\theta=S_\theta d_0+\delta_\theta,\qquad
 \sigma_\theta=S_\theta\sigma_0S_\theta^{\mathsf T},
\end{equation}
where $S_\theta$ is symplectic. The optimization over pure
Gaussian inputs is then
\begin{equation}
\begin{aligned}
 C_{\mathrm G,f}^{\star}(W;E)
 ={}&\inf_{d_0,\sigma_0}
 C_{\mathrm H,f}(W\mid\rho_\theta[d_0,\sigma_0])\\
 \text{subject to }{}&
 \sigma_0+i\Omega\succeq0,\\
 &\sigma_0\Omega\sigma_0=\Omega,\\
 &\mathcal E_S(d_0,\sigma_0)\le E.
\end{aligned}
\label{eq:gaussian-probe-optimization}
\end{equation}
The purity condition is imposed on the joint input.
Although the inner problem is an SDP, the outer problem is
generally nonconvex. Both the purity constraint and the
moment dependence of the inner problem prevent a direct
identification of Eq.~\eqref{eq:gaussian-probe-optimization}
with a single SDP.

\subsubsection{Displacement generators}
We now specialise to the case of estimating displacements, considered in Section~\ref{sec:displacements}.

\paragraph{Proof of Proposition~\ref{prop:displacement}}
We first prove Proposition~\ref{prop:displacement}, which gives a SDP for finding the ultimate attainable precision when estimating a function of displacements.

\begin{proof}
For a probe with zero first moments,
$\langle R_{S,a}R_{S,b}\rangle
=(\sigma_{S,ab}+i\Omega_{S,ab})/2$.
Hence $m=0$ and
$4M=2T^2B(\sigma_S+i\Omega_S)B^{\mathsf T}$.
Substituting these expressions into
Eq.~\eqref{eq:exact-function-SDP} gives the stated constraint. Since $m=0$, the first row and column contain a $1$ on the diagonal and zeros elsewhere. The full matrix is positive semidefinite if and only if the remaining
submatrix is positive semidefinite. Every sensing state with finite mean photon number has a covariance satisfying the two resource constraints. Conversely, every such covariance is realized by a centered
Gaussian sensing state, which admits a pure Gaussian purification using at most $n$ ancilla modes. The tangent
Gram matrix of any pure sensor--ancilla input depends only on this sensing covariance. Replacing it by the Gaussian purification therefore preserves its optimal local cost. Mixed joint inputs cannot improve the optimum, since an accessible purification can only add information. The attaining measurement follows from the pure-state Gram construction.
\end{proof}

No purity constraint is imposed on $\sigma_S$: purity is
recovered on the joint sensor--ancilla system. This is
why the displacement optimization remains convex. For
quadratic generators the same SDP conclusion does not follow.

The control-elimination theorem must also respect the resource constraint. For coherent Gaussian controls $V(s)$,
its randomized input $V(s)|\psi\rangle$ is pure Gaussian in every branch. Thus the construction remains admissible if
classical randomization is allowed and the sensor mode mean photon number remains at most $E$ throughout the control trajectory
at the null point. A constraint on the initial mean photon number alone is insufficient when active controls can inject
energy. For the displacement problem, retaining the randomization record, purifying the preparation, and
applying the moment argument above also gives a Gaussian control-free optimum under this trajectory constraint.

\paragraph{Optimality of a collective single-quadrature
protocol.}
Consider $H=\sum_j x_jp_j$ and the scalar target
$f=a^{\mathsf T}x$, with $a\ne0$. Then
\begin{equation}
 \operatorname{Var}(\hat f)\ge
 \frac{\|a\|^2}{2T^2}
 \bigl(\sqrt{E+1}-\sqrt E\bigr)^2.
 \label{eq:gaussian-scalar-optimum}
\end{equation}
To prove this, restrict to the submodel
$x=ta/\|a\|^2$, for which $f=t$ and the generator is
$p_a/\|a\|$, where
$p_a=\sum_j a_jp_j/\|a\|$. Its conjugate quadrature is $q_a$.
The sensing-energy constraint and the uncertainty relation
imply
\begin{equation}
 \operatorname{Var}(q_a)+\operatorname{Var}(p_a)\le2E+1,
 \qquad
 \operatorname{Var}(q_a)\operatorname{Var}(p_a)\ge\tfrac14,
\end{equation}
and hence
\begin{equation}
 \operatorname{Var}(p_a)
 \le\tfrac12\bigl(\sqrt{E+1}+\sqrt E\bigr)^2.
\end{equation}
The scalar QFI bound proves
Eq.~\eqref{eq:gaussian-scalar-optimum}, including for
arbitrary probes entangled with retained ancillas.
Equality is attained by squeezing $q_a$, with
$E=\sinh^2s$, leaving all orthogonal sensing modes in vacuum,
and reporting $\|a\|q_a/T$ after homodyne detection. A passive
network prepares this collective squeezed mode from one
squeezed vacuum. For $a_j=1/n$, this certifies the
split-squeezed-vacuum architecture used by Brady
\emph{et al.}~\cite{Brady2022EntangledSensors} for the ideal
lossless single-quadrature estimation task.

\paragraph{Optimal cost for both collective quadratures.}
For the model and two targets in
Eqs.~\eqref{eq:dm-displacement-H} and~\eqref{eq:dm-targets},
the optimum is
\begin{equation}
 C_f^\star(I_2;E)=\frac{2}{nT^2}
 \bigl(\sqrt{E+1}-\sqrt E\bigr)^2.
 \label{eq:gaussian-two-quadrature-optimum}
\end{equation}
For a lower bound, restrict to $x_j=f_x$ and $y_j=f_y$
for all $j$. Only the collective mode
$b=n^{-1/2}\sum_j a_j$ is then displaced, with gain
$g=T\sqrt n$. Its mean photon number is at most $E$, while every
other accessible mode may be treated as an unrestricted ancilla.

For this single-mode displacement problem, rotation symmetry
and convexity of
Eq.~\eqref{eq:gaussian-displacement-probe-SDP} allow an
isotropic sensing covariance $\sigma_b=tI_2$, with
$t\le2E+1$, and $V=vI_2$. The averaged cross variable has
the form $C=c_0I_2+c\Omega_1$; $c_0$ only increases the
required $v$ and can be set to zero. For $t>1$, the two
eigenvalues of $i\Omega_1$ give
\begin{equation}
 v\ge\frac{1}{2g^2}
 \max\left\{
 \frac{(1+c)^2}{t+1},
 \frac{(1-c)^2}{t-1}
 \right\}.
\end{equation}
Minimizing over $c$ yields
\begin{equation}
 v_{\min}(t)=\frac{t-\sqrt{t^2-1}}{g^2},
\end{equation}
which decreases with $t$. Taking $t=2E+1$ proves the
lower bound in
Eq.~\eqref{eq:gaussian-two-quadrature-optimum}; the case
$E=0$ follows from the singular block constraint, or by
continuity. The two-mode squeezed probe and commuting
readout described in the main text attain this bound while
remaining unbiased for every nuisance direction. Thus the
submodel lower bound is also tight for the full function
problem.

\section{Non-asymptotic protocol for the example in Section~\ref{sec:three-sensor-example}}
\label{apen:nonasymptEx1}
In this appendix we analyse in detail the problem studied in Section~\ref{sec:three-sensor-example}. After introducing the problem, we first bound the variance given by the multifunction estimation protocol in Ref.~\cite{rubio2020quantum}. We then consider a finite time version of the optimal sensing protocol discussed in the main text. Specifically, our resource is the total interrogation time
$\mathcal T$, summed over all sensing intervals; preparation and readout
times are excluded. Both quantities are sensed in parallel.

Consider the Hamiltonian
\begin{equation}
 H=\sum_{i=1}^{N}\theta_iZ_i
\end{equation}
and the targets $f_1=\sum_{i=1}^{N-1}\theta_i+\theta_N$ and
$f_2=\sum_{i=1}^{N-1}\theta_i-\theta_N$. Define
\begin{equation}
 s=\sum_{i=1}^{N-1}\theta_i,\qquad u=\theta_N,
 \qquad f_1=s+u,\quad f_2=s-u.
\end{equation}
We assume known bounds $|s|,|u|\leq R$, ideal known gates, and noiseless
quantum memories. On the first $N-1$ sensors, define
$\ket{0_{\mathrm L}}=\ket{0}^{\otimes(N-1)}$ and
$\ket{1_{\mathrm L}}=\ket{1}^{\otimes(N-1)}$.
Together with the final sensor, this invariant subspace
has the exact Hamiltonian
\begin{equation}
H_{\mathrm{enc}}=sZ_{\mathrm L}+uZ_N.
\end{equation}
Consequently, changes in the first $N-1$ parameters that
leave their sum $s$ unchanged have no effect on the
encoded dynamics.


\subsection{Optimal signed sensor symmetric strategy}
\label{app:symmetric-two-functions}
Let $A$ denote the $2\times N$ Jacobian for the multifunction estimation problem described above. We show that the optimal locally
attainable cost within the signed sensor symmetric class of Ref.~\cite{rubio2020quantum} is
\begin{equation}
C_{\mathrm{ss}}^\star
=
\frac{
\left[\sqrt{2(N^2-2N+2)}+2(N-1)\right]^2
}{4N^2T^2}.
\label{eq:two-function-ss-optimum}
\end{equation}

The signed sensor symmetric covariance ansatz has equal
single-sensor variances $v\leq1$ and correlations
$\operatorname{Cov}(Z_i,Z_j)=v\eta\omega_i\omega_j$
for $i\neq j$, where $\omega_i\in\{\pm1\}$.
Its QFI satisfies
\begin{equation}
\mathcal J_{\mathrm Q}
\preceq
4T^2v\left[(1-\eta)I_N+
\eta\omega\omega^{\mathsf T}\right].
\end{equation}
Setting $v=1$ and relaxing $\eta$ to the full
positive-definite range $-1/(N-1)<\eta<1$ therefore gives
a lower bound on the attainable cost. We show below that
the minimizing covariance is physically realizable.

Define
\begin{equation}
q:=\frac{\|A\omega\|_2^2}{N}
=
\frac{2}{N}
\left[
\left(\sum_{i=1}^{N-1}\omega_i\right)^2+1
\right].
\end{equation}
Since $\operatorname{Tr}(AA^{\mathsf T})=2N$, decomposing
along $\omega$ and its orthogonal complement gives
\begin{equation}
C_{\mathrm{ss}}
\geq
\frac{1}{4T^2}
\left[
\frac{2N-q}{1-\eta}
+
\frac{q}{1+(N-1)\eta}
\right].
\label{eq:two-function-ss-cost}
\end{equation}
Minimizing the right-hand side over $\eta$ yields
\begin{equation}
T^2C_{\mathrm{ss}}\geq h_N(q),
\qquad
h_N(q):=
\frac{
\left[\sqrt q+\sqrt{(N-1)(2N-q)}\right]^2
}{4N}.
\end{equation}

The function $h_N(q)$ is concave on $[0,2N]$:
after expanding the square, its only nonlinear term
is proportional to $\sqrt{q(2N-q)}$, which is concave.
Consequently, the minimum over the allowed sign vectors
occurs at one of the two attainable endpoints
\begin{equation}
q_{\min}=
\begin{cases}
2/N, & N\ \text{odd},\\
4/N, & N\ \text{even},
\end{cases}
\qquad
q_{\max}=\frac{2[(N-1)^2+1]}{N}.
\end{equation}

For $N\geq5$, $h_N$ is increasing on $[0,2]$, so
$h_N(q_{\min})\geq h_N(2/N)$. Moreover,
\begin{align}
h_N(2/N)
&=
\frac{[1+(N-1)\sqrt{N+1}]^2}{2N^2},
\\
h_N(q_{\max})
&=
\frac{
[\sqrt{(N-1)^2+1}+\sqrt2(N-1)]^2
}{2N^2}.
\end{align}
The first expression is larger because
$\sqrt{N+1}>1+\sqrt2$ and
$N>\sqrt{(N-1)^2+1}$.
For $N=4$, direct substitution gives
\begin{equation}
h_4(q_{\min})=\frac{11+\sqrt{21}}8
>
\frac{7+3\sqrt5}8=h_4(q_{\max}).
\end{equation}
Thus $q_{\max}$ minimizes the bound for every $N\geq4$,
giving Eq.~\eqref{eq:two-function-ss-optimum}.

To establish attainability, choose $\omega_i=1$ for all
$i$ and set
\begin{equation}
r_N=\sqrt{\frac{(N-1)^2+1}{2}},
\qquad
\eta_\star=\frac{r_N-1}{N-1+r_N}.
\end{equation}
This is the minimizing correlation parameter in
Eq.~\eqref{eq:two-function-ss-cost}, and
$0<\eta_\star<1$. For computational-basis states
$\ket z$, labelled by their $Z_i$ eigenvalues
$z_i=\pm1$, define
\begin{equation}
p_z=
\frac{1-\eta_\star}{2^N}
+
\frac{\eta_\star}{2}
\left[
\delta_{z,(1,\ldots,1)}
+
\delta_{z,(-1,\ldots,-1)}
\right],
\qquad
\ket{\psi_\star}=\sum_z\sqrt{p_z}\ket z.
\end{equation}
This pure probe satisfies
$\langle Z_i\rangle=0$ and
$\langle Z_iZ_j\rangle=\eta_\star$ for $i\neq j$.
Its QFI is therefore exactly
\begin{equation}
\mathcal J_{\mathrm Q}
=
4T^2\left[
(1-\eta_\star)I_N+
\eta_\star\boldsymbol{1}\boldsymbol{1}^{\mathsf T}
\right].
\end{equation}
The generators commute, so the pure-state compatibility
condition holds and the QCRB is locally attainable
\cite{matsumoto2002}. This proves
Eq.~\eqref{eq:two-function-ss-optimum}.

Compared with our simultaneous optimum $C_f^\star=1/T^2$,
the symmetric-state cost obeys
\begin{equation}
\frac{C_{\mathrm{ss}}^\star}{C_f^\star}
\longrightarrow
\frac32+\sqrt2
\qquad (N\to\infty).
\end{equation}
For targets normalized as $\bar f_\pm=f_\pm/\sqrt N$,
all costs above are divided by $N$.

\subsection{Coherent phase encoding}
The encoding above reduces the problem exactly to two
independent phase-estimation tasks, for $s$ and $u$.
We now apply a standard coherent phase-estimation
protocol to each, using separate memory registers.
The two registers interact with disjoint groups of
physical sensors, so both phases are acquired in
parallel within the same total sensing time $\mathcal T$. Choose $K\geq1$, put $M=2^K-1$ and $\tau=\mathcal T/M$, and choose $K$
large enough that $2\tau R\leq\pi/3$. Prepare two independent $K$-qubit
memory registers, each in the sine state
\begin{equation}
 \ket{\chi_M}=\sum_{m=0}^M a_m\ket m,
 \qquad
 a_m=\sqrt{\frac{2}{M+2}}
 \sin\!\left(\frac{(m+1)\pi}{M+2}\right).
 \label{eq:sine-register-input}
\end{equation}
Sine states and canonical phase measurements are standard ingredients
of optimal phase estimation~\cite{BerryWiseman2000,NajafiCostaBerry2023}.

For either logical sensor, write $m=\sum_{k=0}^{K-1}2^k b_k$.
During interval $k$, apply the known controlled encoding
$\ket{b_k}\ket{0_{\mathrm L}}\mapsto
\ket{b_k}\ket{b_{k,\mathrm L}}$, evolve freely for $t_k=2^k\tau$,
and undo the encoding. For the $s$ sensor, this encoding applies a controlled
$X$ gate from the memory bit to each of the first $N-1$
physical sensors; for the $u$ sensor, it applies a
controlled $X$ gate to sensor $N$. A memory bit acquires the relative phase
$e^{i2t_k q b_k}$, where $q=s$ or $u$, and the sensor returns to its
initial computational-basis state. The resulting memory state is
\begin{equation}
 \ket{\chi_M(q)}
 =\sum_{m=0}^M a_m e^{i2m\tau q}\ket m,
 \qquad q\in\{s,u\},
 \label{eq:sine-register-output}
\end{equation}
up to a global phase. Both encodings are executed simultaneously, so
\begin{equation}
 \sum_{k=0}^{K-1}t_k=M\tau=\mathcal T.
\end{equation}
Known gates occur between sensing intervals, and no gate is applied
during an interval. The memories retain coherence across all $K$
intervals.

\subsection{Readout and a finite mean-square-error bound}
Measure each memory with the canonical phase POVM
\begin{equation}
 E(d\hat\phi)=\frac{d\hat\phi}{2\pi}
 \ket{e_{\hat\phi}}\!\bra{e_{\hat\phi}},
 \qquad
 \ket{e_{\hat\phi}}=\sum_{m=0}^M e^{im\hat\phi}\ket m,
 \qquad \hat\phi\in[-\pi,\pi).
\end{equation}
Here the phase vectors are unnormalized. This POVM can be realized
using an inverse Fourier measurement with a uniformly randomized
phase offset~\cite{NajafiCostaBerry2023}. For $\phi=2\tau q$, the outcome
density is
\begin{equation}
 p(\hat\phi\mid\phi)=\frac{1}{2\pi}
 \left|\sum_{m=0}^M a_m e^{im(\phi-\hat\phi)}\right|^2.
\end{equation}
Let $\delta\in[-\pi,\pi)$ be the wrapped difference
$\hat\phi-\phi$. Its distribution is independent of $\phi$, and
\begin{align}
 \mathbb E\!\left[4\sin^2(\delta/2)\right]
 &=2\left(1-\sum_{m=0}^{M-1}a_ma_{m+1}\right)\nonumber\\
 &=2\left[1-\cos\!\left(\frac{\pi}{M+2}\right)\right]
 \leq\frac{\pi^2}{(M+2)^2}.
 \label{eq:sine-periodic-risk}
\end{align}
Since $\delta^2\leq(\pi^2/4)\,4\sin^2(\delta/2)$, it follows that
\begin{equation}
 \mathbb E[\delta^2]\leq\frac{\pi^4}{4(M+2)^2}.
\end{equation}

To obtain a real-valued estimate, define
\begin{equation}
 \hat q=\frac{1}{2\tau}
 \operatorname{clip}(\hat\phi,-2\tau R,2\tau R),
\end{equation}
where $\operatorname{clip}(x,a,b)=\min\{b,\max\{a,x\}\}$.
The true phase lies in $[-b,b]$ with $b=2\tau R\leq\pi/3$.
Clipping cannot increase the ordinary phase error when no wrapping
occurs. When wrapping occurs, $|\delta|\geq\pi-b\geq2b$, whereas the
clipped error is at most $2b$. Thus
\begin{equation}
 (\hat q-q)^2\leq\frac{\delta^2}{4\tau^2},
 \qquad
 \mathbb E[(\hat q-q)^2]
 \leq\frac{\pi^4}{16\tau^2(M+2)^2}
 \leq\frac{\pi^4}{16\mathcal T^2}.
 \label{eq:sine-scalar-finite-risk}
\end{equation}
This bound is uniform over $q\in[-R,R]$, includes estimator bias and
phase-wrapping errors, and requires one complete phase-estimation run
rather than an asymptotic number of independent repetitions.

\subsection{Simultaneous function estimation}
After measurement we return $\hat f_1=\hat s+\hat u$ and $\hat f_2=\hat s-\hat u$.
For every realization,
\begin{equation}
 (\hat f_1-f_1)^2+(\hat f_2-f_2)^2
 =2(\hat s-s)^2+2(\hat u-u)^2.
\end{equation}
Applying Eq.~\eqref{eq:sine-scalar-finite-risk} to both registers gives
\begin{equation}
 \mathcal R_f:=\mathbb E\!\left[
 (\hat f_1-f_1)^2+(\hat f_2-f_2)^2\right]
 \leq\frac{\pi^4}{4\mathcal T^2}
 =\frac{\pi^4}{4}\,C_{\mathrm{local}}^\star(I_2,\mathcal T),
 \label{eq:sine-three-sensor-finite-risk}
\end{equation}
where $C_{\mathrm{local}}^\star(I_2,\mathcal T)=1/\mathcal T^2$
is the locally attainable optimum for this example. The finite-resource
mean-square error is therefore within a factor $\pi^4/4\simeq24.35$
of the local optimum.

\subsection{Asymptotic constant}
For fixed $\tau>0$ satisfying the prior-range condition, the sine-state
phase distribution has
$\mathbb E[\delta^2]=[\pi^2+o(1)]/M^2$ as $M\to\infty$
\cite{NajafiCostaBerry2023}. Clipping can only reduce the error above,
so the same construction satisfies
\begin{equation}
 \mathbb E[(\hat q-q)^2]
 \leq\frac{\pi^2+o(1)}{4\mathcal T^2},
 \qquad
 \mathcal R_f\leq\frac{\pi^2+o(1)}{\mathcal T^2}.
\end{equation}
This is consistent with the $\pi$-corrected scalar Heisenberg limit
for a fixed prior and a constraint on total sensing time
\cite{Gorecki2020Pi}. The constant $\pi^4/4$ is a finite-resource
guarantee; $\pi^2$ is the sharper asymptotic factor. The protocol uses
quantum memory and known gates between sensing intervals and does not
establish global control elimination over one uninterrupted interval.

\section{QFI saturating measurement for the example in Section~\ref{example3}}
\label{apen:QFImeas}
In this appendix we present an explicit measurement that saturates the QFI for the example discussed in Section~\ref{example3}. We consider estimating parameters coupled via the Hamiltonian $H=\theta_1h_1+\theta_2h_2+\theta_3h_3$. From the above derivatives, we can write down the SLD operators (at $\theta=0$) as
\begin{equation}
    L_i=2(\partial_{\theta_i}\ket{\psi}\bra{\psi}+\ket{\psi}(\partial_{\theta_i}\bra{\psi}))
\end{equation}
From this we can arrive at the measurement defined by the following vectors though $\Pi_i=\ket{m_i}\bra{m_i}$:
\begin{equation}
    \begin{split}
        \ket{m_0}&=\frac{\ket{\Phi^-}+i\ket{\Psi^-}+\ket{\Psi^+}-i\ket{\Phi^+}}{2}\;,\\
        \ket{m_1}&=\frac{\ket{\Phi^-}+i\ket{\Psi^-}-\ket{\Psi^+}+i\ket{\Phi^+}}{2}\;,\\
        \ket{m_2}&=\frac{\ket{\Phi^-}-i\ket{\Psi^-}+\ket{\Psi^+}+i\ket{\Phi^+}}{2}\;,\\
        \ket{m_3}&=\frac{\ket{\Phi^-}-i\ket{\Psi^-}-\ket{\Psi^+}-i\ket{\Phi^+}}{2}\;.
    \end{split}
\end{equation}
By construction this POVM satisfies positivity, and one can verify that it sums to 1. One can verify that the probabilities and their derivatives are $p_i=\text{Tr}[\rho\Pi_i]=1/4$ and
\begin{equation}
    \begin{split}
      & \text{Tr}[\partial_{\theta_1}\rho\Pi_0] =T/2\;,\quad \text{Tr}[\partial_{\theta_2}\rho\Pi_0] =T/2\;,\quad \text{Tr}[\partial_{\theta_3}\rho\Pi_0] =T/2\\
       & \text{Tr}[\partial_{\theta_1}\rho\Pi_1] =T/2\;,\quad \text{Tr}[\partial_{\theta_2}\rho\Pi_1] =-T/2\;,\quad \text{Tr}[\partial_{\theta_3}\rho\Pi_1] =-T/2\\
       & \text{Tr}[\partial_{\theta_1}\rho\Pi_2] =-T/2\;,\quad \text{Tr}[\partial_{\theta_2}\rho\Pi_2] =T/2\;,\quad \text{Tr}[\partial_{\theta_3}\rho\Pi_2] =-T/2\\
       & \text{Tr}[\partial_{\theta_1}\rho\Pi_3] =-T/2\;,\quad \text{Tr}[\partial_{\theta_2}\rho\Pi_3] =-T/2\;,\quad \text{Tr}[\partial_{\theta_3}\rho\Pi_3] =T/2\;.
    \end{split}
\end{equation}
The CFI is $4T^2I_3=\QFI$. At the null point, assigning the
estimate $(1,1,1)^{\mathsf T}/(2T)$, $(1,-1,-1)^{\mathsf T}/(2T)$,
$(-1,1,-1)^{\mathsf T}/(2T)$, or $(-1,-1,1)^{\mathsf T}/(2T)$ to
outcomes $0,1,2,3$, respectively, gives a locally unbiased estimator with
$V_{\boldsymbol\theta}=I_3/(4T^2)$.

\bibliographystyle{unsrt}
\bibliography{Reference} 
\end{document}